\RequirePackage{etex}
\documentclass{aa}
\usepackage[labelfont=bf]{caption} % Ensures standard caption formatting
\usepackage{graphicx}
\usepackage{etex}
\usepackage{txfonts}
\usepackage{lipsum}
\usepackage{adjustbox}
\usepackage{caption}
\usepackage{subcaption}         
\usepackage{lscape}          
\usepackage{placeins}           
\usepackage{xcolor} 
\usepackage{ulem} 
\usepackage{arydshln}
\usepackage{soul}
\usepackage{hhline}
\begin{document}

%\title{Negative spectral lags in gamma-ray bursts}
\title{Negative spectral lags in gamma-ray bursts: spectral evolution
versus pair opacity}
\titlerunning{Negative spectral lags in gamma-ray bursts}

\author{C.~Maraventano\inst{1,2}
   \and
        R.~Mochkovitch\inst{3}
   \and
        F.~Daigne\inst{3,4}}

\institute{Dipartimento di Fisica e Chimica -- Emilio Segr\`e,
           Universit\`a di Palermo, via Archirafi 36, 90123 Palermo, Italy
      \and
           INAF -- Osservatorio Astronomico di Brera, Via E. Bianchi 46,
           I-23807 Merate (LC), Italy
      \and
           Sorbonne Universit\'e, CNRS, UMR 7095, Institut d'Astrophysique
           de Paris, 98 bis bd Arago, 75014 Paris, France
      \and
           Institut Universitaire de France, Minist\`ere de l'Enseignement
           Sup\'erieur et de la Recherche, 1 rue Descartes,
           75231 Paris Cedex F-05, France}

\date{}

\abstract
{Spectral lags are time delays between gamma-ray burst (GRB) light curves in
different energy bands. A positive lag, with the harder band peaking first,
follows from the hard-to-soft spectral evolution of the prompt emission; a
negative one does not. Lags are predominantly positive below a few MeV, but a
large fraction is negative above 30~MeV, and these are usually attributed to an
additional spectral component, although they could also arise within a single
one whose high-energy photons are suppressed by $\gamma\gamma$ pair opacity.}
{We investigate negative lags in a single-component spectrum: how spectral
evolution controls the lags between the \textit{Fermi} GBM and LLE bands, and
when pair opacity alone produces them.}
{We compute single-pulse light curves in four bands from 10~keV to 100~MeV,
with evolving luminosity, spectrum and Lorentz factor, including
$\gamma\gamma$ opacity, and apply the model to GRB~160625B.}
{Without pair opacity, the evolution of the high-energy photon index $\beta$
controls $\tau_{14}$, the lag between the lowest and highest bands, leaving the
others unchanged. A hardening of the high-energy spectrum, with $\beta$
increasing, reduces $\tau_{14}$ and can make it negative. This reproduces the
change in the lag ordering between the two pulses of GRB~160625B
($2.8\sigma$) for a change in $\beta$ of only 0.22. In these bands, pair
opacity gives negative lags only for low Lorentz factors; assuming a
correlation between $\Gamma$ and luminosity, they never occur for
$\Gamma\propto L^{1/4}$ and only below $5\times10^{51}$~erg~s$^{-1}$ for
$\Gamma\propto L^{1/2}$.}
{Pair opacity in a single-component spectrum is therefore not expected to
produce negative lags in LLE-detected bursts. A hardening high-energy index
can, but the effect weakens at high luminosity, and half of the negative lags
in the LLE sample exceed the largest amplitude it reaches, leaving the delayed
emergence of a distinct high-energy component as the most likely explanation.}

\maketitle

\nolinenumbers

\section{Introduction}

Spectral lags, the delays between gamma-ray burst (GRB) light curves measured
in different energy bands, are a well-established property of the prompt
emission of GRBs and are usually obtained by cross-correlating their light curves
\citep{band1997gamma, peterson1998uncertainties}. Long GRBs, whose prompt
emission lasts more than 2~s, commonly show lags from fractions of a second to
several seconds \citep{norris2005long, ukwatta2010spectral}, whereas short GRBs
show negligible ones \citep{norris2006short, bernardini2015comparing}.

Early studies with the Burst and Transient Source Experiment (20~keV--2~MeV)
aboard the \textit{Compton Gamma Ray Observatory} established that long GRBs predominantly display positive lags, in which low-energy photons arrive on average later than high-energy ones,
with only about 10--20\% of bursts showing negative lags
\citep{hakkila2007gamma}, a picture later confirmed in the hard X-ray band by
the Burst Alert Telescope (BAT) aboard \textit{Swift} \citep{ukwatta2010spectral, bernardini2015comparing}. \textit{Fermi} extended the measurement over a far wider range, through its Gamma-ray Burst Monitor (GBM, 8~keV--40~MeV;
\citealt{meegan2009fermi}), the Large Area Telescope (LAT, above about 100~MeV;
\citealt{atwood2009large}), and the LAT Low Energy (LLE) technique, which
bridges the two by reconstructing photon energies between 30 and 100~MeV
\citep{pelassa2010lat}. These observations reveal a qualitatively different
regime, with negative lags appearing frequently in the LLE range
and systematically above 100~MeV
\citep{ackermann2013multiwavelength, ajello2019decade}. \citet{maraventano2025high} (hereafter M25) measured the lags between the GBM and LLE bands for a sample of 70 bursts detected by the LLE with high significance, and found about 37\% of them to be significantly negative, against the 10--20\% found at
lower energies.

Lags are shaped by the evolution of both the spectral and the temporal
parameters of the emitting region, and therefore probe the spectral evolution of
the prompt emission directly. Positive lags are naturally accounted for by its
hard-to-soft evolution \citep{kocevski2003connection, ryde2005interpretations,
shao2017new}, and \citet{hafizi2007time} showed analytically how the lag between
two bands follows from the evolution of the spectral parameters around the pulse
maximum. A further contribution may come from high-latitude emission, since
photons radiated at angles increasingly offset from the line of sight arrive
progressively delayed and redshifted \citep{peng2011spectral, uhm2016evidence}.

Negative lags are harder to interpret. They have most commonly been attributed
to the delayed onset of an additional high-energy component, identified either
as early afterglow emission of external origin \citep{gupta2021grb} or as
inverse Compton radiation from internal dissipation \citep{bovsnjak2009prompt,
bovsnjak2014spectral, chakrabarti2018spectral}. A physically distinct scenario
ascribes them instead to a single spectral component whose high-energy cutoff
evolves under $\gamma\gamma$ pair-production opacity: a compact and dense
emitting region is opaque above an energy that depends on the photon density and
on the bulk Lorentz factor $\Gamma$ of the outflow, so that the highest-energy
photons are initially suppressed and escape only as the outflow expands and
becomes transparent \citep{lithwick2001lower, granot2008opacity,
hascoet2011consequences, hascoet2012fermi}. Negative lags then arise without a second emission component.

\citet{maraventano2026time} (hereafter M26) recently studied the connection between lags and
spectral evolution in two bright \textit{Fermi} bursts with broadband GBM and
LLE coverage, \object{GRB 160625B} and \object{GRB 190114C}. In GRB~160625B they
found that the lag between the lowest- and highest-energy bands exceeds those
between the lowest and the intermediate bands in the first pulse, but falls
below both in the late pulse. Over the same interval the high-energy spectral
index softens in the first pulse and hardens in the late one. That work
identified the single-component opacity scenario as physically viable but
observationally elusive, leaving open a quantitative assessment of the
conditions under which this mechanism can produce observable negative lags, and
of whether it can operate in bursts bright enough to be detected in the LLE band.

Here we address that question with a single-pulse model in which the bolometric
luminosity, the peak energy, the spectral indices, and the bulk Lorentz factor
all evolve with time, computing synthetic light curves in four energy bands
matching the GBM and LLE coverage, and deriving the corresponding lags. We first
establish how each spectral parameter separately controls the lags, and then
determine the conditions on the Lorentz factor and on the injected power under
which $\gamma\gamma$ annihilation can produce a negative lag,
and whether such conditions can be met once the observed correlation between
Lorentz factor and luminosity is imposed.

The paper is structured as follows. In Sect.~\ref{sec:synthetic} we compute
synthetic light curves and lags, first in the regime where $\gamma\gamma$
annihilation is negligible (Sect.~\ref{sec:lagsevol}), where the results are
independent of the assumed prompt emission model, and where we also apply the
model to GRB~160625B (Sect.~\ref{sec:160625B}). We then turn to the regime where
$\gamma\gamma$ annihilation becomes important (Sect.~\ref{sec:gammagamma}), which
requires specifying a dissipation radius, and return to GRB~160625B to constrain
its Lorentz factor (Sect.~\ref{sec:160625B_gg}). We discuss the results in
Sect.~\ref{sec:discussion} and give our conclusions in
Sect.~\ref{sec:conclusions}.

\section{Synthetic light curves and lags} \label{sec:synthetic}

Throughout this work we use the four energy bands adopted by M25 and M26,
10--100~keV, 150--500~keV, 0.5--1~MeV, and 30--100~MeV, hereafter bands 1 to 4:
bands 1--3 lie within the energy range of the \textit{Fermi} GBM, and band 4
corresponds to the LLE band. We denote by $\tau_{1j}$ the lag between band 1 and
band $j$.

Before turning to the numerical results, it is useful to recall which spectral
properties control the lag. In Appendix~\ref{sec:link} we summarize the analytic
relation of \citet{hafizi2007time}, which expresses the lag between two energy
bands as a weighted sum of the logarithmic time derivatives of the peak energy
and of the two spectral indices, divided by the curvature of the light curve at
its maximum. The weights $f_{E_{\rm p}}$, $f_\alpha$, and $f_\beta$ depend only
on the spectral shape and on the two bands, and it is their relative size that
matters here. For the band~1--band~4 pair, and for a peak energy between 0.1 and
3~MeV, $|f_\beta|$ exceeds $f_{E_{\rm p}}$ by a factor that decreases from 14 to
4.5 and $|f_\alpha|$ by a factor that decreases from 23 to 1.6, whereas for the
band~1--band~2 and band~1--band~3 pairs $|f_\beta|$ becomes negligible once the
peak energy exceeds a few hundred keV. The high-energy lag $\tau_{14}$ is
therefore expected to be controlled by the evolution of $\beta$, and the other
two by that of $E_{\rm p}$, which is what the numerical results below confirm.
Appendix~\ref{sec:laglum} combines the same relation with the Yonetoku relation
to show that spectral evolution alone predicts only a weak lag--luminosity
correlation.

We now turn to a direct numerical calculation of the light curves, which avoids
the linear expansion around the pulse maximum adopted in
Appendix~\ref{sec:analytic} and is therefore valid for arbitrarily large lags and
for strongly asymmetric pulses. We prescribed the time evolution of the
luminosity, of the peak energy, of the spectral indices, and of the bulk Lorentz
factor, integrated the resulting spectrum over each energy band at every time
step, and obtained the lags from the difference between the peak times of the
light curves. In this section we use this model to study how the evolution of the
spectral indices affects the lags (Sect.~\ref{sec:lagsevol}) and to test the
result on GRB~160625B (Sect.~\ref{sec:160625B}); the effect of $\gamma\gamma$
pair-production opacity is considered in Sect.~\ref{sec:gammagamma}.

\subsection{The pulse model} \label{sec:lightcurves}

We computed single-pulse light curves in the four energy bands defined above,
with the spectral indices either held fixed or
allowed to evolve.

For the bolometric pulse profile we adopted the analytic form
\begin{equation}
    L=L_{\rm peak} \times \left\{\begin{array}{rcll}
    &&\sin(3\pi t/4) \ \ &(t<0.837 \ {\rm s})\\
    &&2.126\,\exp(-t) \ \ &(t>0.837 \ {\rm s})
    \end{array} \right.\,,
    \label{eq:pulse}
\end{equation}
where the numerical coefficients are chosen so that both the profile and its
derivative are continuous at the transition. The bolometric pulse peaks at
$t=2/3$~s and has a total duration of about 3~s.

The peak energy is assumed to decay exponentially from the onset of the pulse,
reproducing the hard-to-soft behavior observed in the majority of pulses
\citep{hakkila2011unification, shao2017new, lu2018comprehensive}, and to track
the luminosity as $E_{\rm p}\propto L^{1/2}$. Inserting the declining branch of
Eq.~(\ref{eq:pulse}) gives
\begin{equation}
    E_{\rm p} = 200\,\left(2.126\,L_{\rm peak,52}\right)^{1/2}\exp(-t/2)
        \simeq 290\,L_{\rm peak,52}^{0.5}\,\exp(-t/2)\ \ \ {\rm keV}\,,
    \label{eq:ep}
\end{equation}

We used this expression over the whole pulse, including the rising phase, so that the spectrum evolves from hard to soft throughout. The decay timescale of Eq.~(\ref{eq:ep}) is a phenomenological prescription rather than a property of
the source.

This prescription plays two distinct roles. Its normalization is set by the
Yonetoku relation, which fixes the peak energy expected for a burst of a given
peak luminosity; this is a correlation between bursts, and we use it here only
to place each synthetic pulse at a plausible peak energy. Its time dependence,
on the other hand, amounts to assuming that $E_{\rm p}$ tracks the luminosity
within the pulse, which is the correlation first reported by
\citet{golenetskii1983} and since confirmed in time-resolved spectra
\citep{borgonovo2001, ghirlanda2010, burgess2019}. Written as
$L\propto E_{\rm p}^{\kappa}$, our choice corresponds to $\kappa=2$, in
agreement with the value $\kappa_{\rm d}=2.14\pm0.44$ measured by
\citet{lu2010} for the decaying phase of GRB pulses, which is the branch from
which Eq.~(\ref{eq:ep}) is derived.

The low- and high-energy spectral indices are either kept
constant or allowed to evolve as
\begin{equation}
    \alpha=\alpha_0\,\exp(\pm t/t_\alpha),\qquad
    \beta=\beta_0\,\exp(\pm t/t_\beta),
    \label{eq:indices}
\end{equation}
where the positive sign corresponds to an index becoming more negative with time
and the negative sign to an index becoming less negative. In the latter case
$\beta$ is capped at $-2.1$, so that the high-energy part of the spectrum
remains steep enough for the bolometric luminosity to converge. The low-energy
index is likewise required to stay above $-2$, below which the spectrum has no
$\nu F_\nu$ peak and $E_{\rm p}$ is no longer defined; with the timescales
adopted here $\alpha$ never falls below $-1.4$, so the condition is never
approached. In what follows we label each case by the behavior of the two indices, writing
$\alpha_f\,\beta_i$, for instance, for a fixed $\alpha$ and an increasing
$\beta$: the subscripts $f$, $i$, and $d$ denote an index that is fixed,
increasing (becoming less negative), or decreasing (becoming more negative).

Throughout this work luminosities are isotropic equivalent, and the peak energy
of Eq.~(\ref{eq:ep}) is defined in the source frame, as in the Yonetoku
relation. The four energy bands are instead those of the detector and are
therefore defined in the observer frame: the light curve of a band $[E_i,E_j]$
is obtained by integrating the spectrum between $(1+z)E_i$ and $(1+z)E_j$. The
pulse profile of Eq.~(\ref{eq:pulse}) and the evolution laws of
Eqs.~(\ref{eq:ep})--(\ref{eq:indices}) are prescribed as functions of
source-frame time, and the lags are obtained from the peak times of the light
curves expressed in observer time, $t_{\rm obs}=(1+z)\,t$, so that they can be
compared directly with the measured ones. Unless stated otherwise, the
calculations assume $z=0$; a finite redshift is adopted only for GRB~160625B in
Sects.~\ref{sec:160625B} and~\ref{sec:160625B_gg}.

The light curves were computed on a uniform time grid of step $\Delta t=1$~ms
covering the first 10~s of the pulse, and the spectrum was integrated over each
band on 300 linearly spaced energy bins. The peak time of each light curve is
obtained by fitting a parabola to the three points around the maximum, which
locates it to better than $\Delta t$ and makes lags shorter than the time step
measurable. Halving the time step changes the lags of the reference case by less
than $10^{-5}$~s, and doubling the number of energy bins by less than
$10^{-4}$~s, so that the numerical uncertainty on the lags quoted below is of
order $10^{-4}$~s.

As a reference case we fixed $L_0=10^{53}$~erg~s$^{-1}$,
$\alpha_0=-1$, $\beta_0=-2.5$, $t_\alpha=30$~s and $t_\beta=8$~s. The spectral indices lie within the 68\% range of the distributions measured in the \textit{Fermi} GBM spectral catalog, whose medians are $\alpha=-1.08$ and $\beta=-2.20$ for time-integrated spectra
\citep{poolakkil2021fermi}. The peak luminosity is typical of the bright bursts for
which lags can be measured in the LLE band. What enters Eq.~(\ref{eq:lag}) is
the variation of each index over the pulse, and
$t_\alpha$ and $t_\beta$ were chosen so that this variation is comparable to the
one found in time-resolved spectroscopy of individual pulses: $\beta$ hardens
from $-2.5$ to $-2.3$ by the pulse maximum, and $\alpha$ changes by about 0.2
over the following few seconds.

\begin{figure*}[!ht]
\centering
\includegraphics[width=0.8\textwidth]{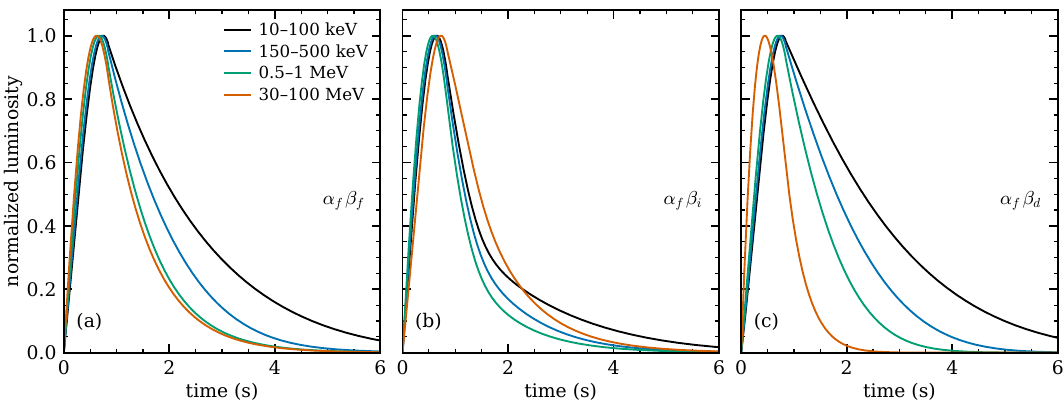}
\caption{Lags from spectral evolution. Normalized light curves in the four energy bands, computed with $L_{\rm peak}=10^{53}$~erg~s$^{-1}$,
$\alpha_0=-1$, $\beta_0=-2.5$, and $z=0$, the outflow being transparent at all the energies considered. Panel (a), $\alpha_f\,\beta_f$: both spectral indices held constant.
Panel (b), $\alpha_f\,\beta_i$: $\alpha$ held constant and $\beta$ increasing,
with $t_\beta=8$~s and capped at $-2.1$. Panel (c), $\alpha_f\,\beta_d$:
$\alpha$ held constant and $\beta$ decreasing, with $t_\beta=8$~s. Bands: 10--100~keV (black), 150--500~keV (blue),
0.5--1~MeV (green), and 30--100~MeV (orange). Each curve is normalized to its
own maximum.}
\label{fig:lightcurves_normalized}
\end{figure*}

With these parameters we computed the light curves in the four spectral
intervals. The resulting lags are listed in Table~\ref{tab:values}.
Figure~\ref{fig:lightcurves_normalized} shows the light curves obtained when
$\alpha$ and $\beta$ are both held constant (panel~a) and when $\alpha$ is held
constant while $\beta$ becomes either less negative (panel~b) or more negative
(panel~c). Letting $\alpha$ evolve instead of $\beta$ changes the three lags by
at most $1\times10^{-2}$~s with respect to the constant case; these cases are
listed in Table~\ref{tab:values} but not shown in the figure. The effect of
$\alpha$ is additive and essentially independent of that of $\beta$, as can be
seen by comparing the $\alpha_f\,\beta_d$ and $\alpha_d\,\beta_d$ columns. We
have verified that the combination $\alpha_d\,\beta_i$ behaves in the same way,
and it is therefore omitted from the table.

\subsection{Lags from spectral evolution} \label{sec:lagsevol}

Table~\ref{tab:values} shows that the lags $\tau_{12}$ and $\tau_{13}$ are essentially unchanged from one case to the next, whereas $\tau_{14}$ varies from $0.13$~s when the indices are fixed to $0.33$~s when $\beta$ steepens and to $-0.09$~s when $\beta$ hardens, changing sign in the last case. This is what the analytic approximation of Appendix~\ref{sec:link} predicts. For the band~1--band~4
pair, $|f_\beta|$ exceeds both $f_{E_{\rm p}}$ and $|f_\alpha|$ by a factor of a few for $E_{\rm p}\sim0.6$~MeV, the value reached at the pulse maximum for this luminosity (Fig.~\ref{fig:f1}d), and more generally as long as the peak energy remains below a few MeV, so that the $f_\beta\,\dot b$ term in Eq.~(\ref{eq:lag}) can overcome the positive contribution of the hard-to-soft evolution of $E_{\rm p}$ and reverse the sign of the lag. For the narrower pairs
of Fig.~\ref{fig:f1}b and c, by contrast, $|f_\beta|$ becomes negligible for $E_{\rm p}\gtrsim300$~keV and $E_{\rm p}\gtrsim600$~keV, respectively, because the hard band then lies below the break of the spectrum, so that the evolution of $\beta$ does not affect $\tau_{12}$ and $\tau_{13}$ and no reversal occurs. Negative lags are therefore not a generic outcome of spectral evolution, but one that requires both a hardening high-energy slope and a sufficiently wide separation between the two bands, so that the hard band lies above the spectral
break, where the photon index is $\beta$.

The magnitude of this effect depends on the burst
luminosity. Since $E_{\rm p}$ scales as $L_{\rm peak}^{1/2}$ through the Yonetoku relation,
while the four bands are fixed in observed energy, the position of band~4
relative to the spectral peak changes with $L$: at
$L_{\rm peak}=10^{52}$~erg~s$^{-1}$ the band lies between about 140 and 480 times
$E_{\rm p}$, whereas at $10^{54}$~erg~s$^{-1}$ it lies only about 15 to 50 times
above it. In both cases band~4 samples the high-energy power law, but the weight
of $\beta$ relative to that of $E_{\rm p}$ decreases as the band approaches the
peak: for the band~1--band~4 pair, $|f_\beta|/f_{E_{\rm p}}$ falls from about 9 to
about 4.5 when $E_{\rm p}$ rises from 0.3 to 3~MeV (Fig.~\ref{fig:f1}d). As a
result, the negative lag produced by a hardening $\beta$ decreases in magnitude
from $-14.4\times10^{-2}$~s at $10^{52}$~erg~s$^{-1}$ to $-3.1\times10^{-2}$~s
at $10^{54}$~erg~s$^{-1}$, that is, the most luminous bursts are expected to
show the smallest lags in absolute value. This is a weak trend similar to the
one found analytically in Appendix~\ref{sec:laglum}, obtained here by an
independent route.

The amplitude of the negative lag depends on how rapidly $E_{\rm p}$ declines,
and therefore on the index of the intrapulse $E_{\rm p}$--luminosity
correlation. Repeating the reference calculation with
$E_{\rm p}\propto\exp(-0.67\,t)$, that is $\kappa=1.5$ and thus outside the
range measured by \citet{lu2010} for the decaying phase, $\tau_{14}$ in the
$\alpha_f\,\beta_i$ case changes from $-8.5$ to $-5.9\times10^{-2}$~s at
$L_{\rm peak}=10^{53}$~erg~s$^{-1}$, while its luminosity dependence steepens from
$-14.4$, $-8.5$, and $-3.1$ to $-12.3$, $-5.9$, and $-0.2\times10^{-2}$~s at
$10^{52}$, $10^{53}$, and $10^{54}$~erg~s$^{-1}$, respectively. The sign reversal therefore
survives a change of the index well beyond its measured uncertainty, with an
amplitude reduced by about 30\%. A faster decline of $E_{\rm p}$ strengthens the
positive $f_{E_{\rm p}}\,{\dot e}_{\rm p}$ term, so that negative lags disappear
altogether in the most luminous bursts.

The frequency of a hardening $\beta$ in the burst population is poorly
constrained. The evolutionary patterns classified in the
literature, namely hard-to-soft, intensity-tracking, and their combinations,
refer to $E_{\rm p}$ and to the low-energy index $\alpha$
\citep[e.g.,][]{wang2024}, not to $\beta$. The requirement of a hardening
high-energy slope is therefore not in conflict with the hard-to-soft evolution
of the peak energy, which our model reproduces throughout the pulse. The
evolution of $\beta$ is instead poorly characterized: it is the least
well-constrained parameter of the Band function, with uncertainties that grow as
the slope steepens \citep{yu2016}, and its time evolution shows no clear
population trend and has not been analyzed systematically \citep{wang2024}.
Where it has been measured, both behaviors occur, and even within the same
burst: M26 find $\beta$ softening in the first pulse of
GRB~160625B and hardening in the late one. The mechanism discussed here thus
requires a spectral behavior that is neither unusual nor excluded, but whose
frequency is at present unknown. Establishing it would require time-resolved
spectra with an energy coverage broad enough to constrain $\beta$, which is
precisely the GBM--LLE combination used here.

\begin{table}[t]
\caption{Spectral lags for different assumptions on the evolution of the
spectral indices.}
\label{tab:values}
\renewcommand{\arraystretch}{1.2}
\centering
\begin{tabular}{lccccc}
\hline\hline
Lag & $\alpha_f\,\beta_f$ & $\alpha_d\,\beta_f$ & $\alpha_f\,\beta_d$ &
$\alpha_d\,\beta_d$ & $\alpha_f\,\beta_i$ \\
($10^{-2}$ s) & & & & & \\
\hline
$\tau_{12}$ & \phantom{$-$}3.2 & \phantom{$-$}4.2 & \phantom{$-$}3.1 & \phantom{$-$}4.0 & \phantom{$-$}2.8 \\
$\tau_{13}$ & \phantom{$-$}8.8 & \phantom{$-$}9.8 & \phantom{$-$}8.5 & \phantom{$-$}9.5 & \phantom{$-$}7.4 \\
$\tau_{14}$ & \phantom{$-$}12.8 & \phantom{$-$}13.8 & \phantom{$-$}32.7 & \phantom{$-$}33.4 & $-8.5$ \\
\hline
\end{tabular}
\tablefoot{Lags between band 1 (10--100~keV) and bands 2 (150--500~keV),
3 (0.5--1~MeV), and 4 (30--100~MeV). Subscripts $f$, $d$, and $i$ denote an
index that is fixed, decreasing (i.e., becoming more negative), or increasing
(i.e., becoming less negative), the evolution following
Eq.~(\ref{eq:indices}) with $t_\alpha=30$~s and $t_\beta=8$~s. All cases use
$L_{\rm peak}=10^{53}$~erg~s$^{-1}$, $\alpha_0=-1$, $\beta_0=-2.5$, and
$z=0$, and the outflow is transparent at all the energies considered.}
\end{table}

\begin{figure*}[!ht]
\sidecaption
\includegraphics[width=12cm]{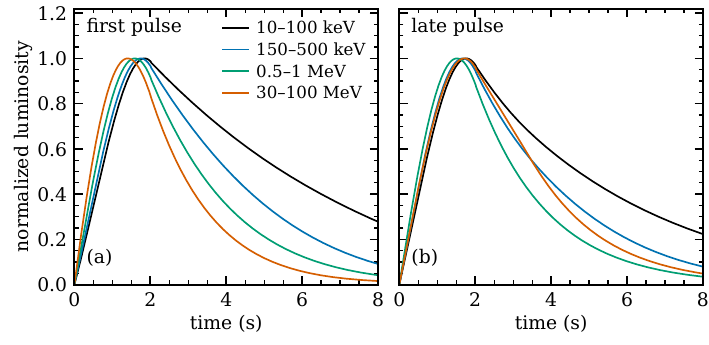}
\caption{Lags from spectral evolution. Normalized light curves in the four energy bands for our model of GRB~160625B,
computed with $z=1.406$ and $\Gamma=300\,\exp(-t/5)$, with the low-energy index
held constant at $\alpha=-1$. Unlike Fig.~\ref{fig:lightcurves_normalized} and
Table~\ref{tab:values}, this model is luminous enough for $\gamma\gamma$
opacity to matter: computed as in Sect.~\ref{sec:tau}, it shortens
$\tau_{14}$ by $0.7\times10^{-2}$~s in the late pulse and by
$0.1\times10^{-2}$~s in the first one. Panel (a): first pulse (time bins a and b), with
$L_{\rm peak}=3.2\times10^{53}$~erg~s$^{-1}$ and $\beta$ decreasing from $-2.35$
to $-2.64$ over the whole pulse. Panel (b): late pulse (time bins c and d), with
$L_{\rm peak}=4.0\times10^{53}$~erg~s$^{-1}$ and $\beta$ increasing from $-2.82$
to $-2.60$ during the first 3~s in the observer frame and kept constant
afterward. Each peak luminosity is the mean of the two bins of the corresponding
pulse, and the values of $\beta$ are those measured by
M26. Bands: 10--100~keV (black), 150--500~keV (blue), 0.5--1~MeV (green), and
30--100~MeV (orange). Each curve is normalized to its own
maximum.}
\label{fig:GRB160625B_pulses}
\end{figure*}

\subsection{Application to GRB~160625B} \label{sec:160625B}

The light curves of \object{GRB 160625B} in the four energy bands defined above,
its spectral properties, and its measured lags are taken from M26 (their
Fig.~1 and Tables~1 and~3). The lag $\tau_{14}$ exceeds both $\tau_{12}$ and
$\tau_{13}$ in the first two time bins (a and b), but becomes smaller than
either of them in the last two (c and d). This burst therefore offers a direct
test of the mechanism identified in Sect.~\ref{sec:lagsevol}, since it occurs
within a single event. We do not attempt to reproduce its detailed light-curve
and spectral evolution; we show only that, with the pulse model of
Sect.~\ref{sec:lightcurves}, the change in the ordering of the lags follows from
the evolution of $\beta$ alone.

The redshift, $z=1.406$, and the luminosities are those adopted by
M26, who report isotropic-equivalent luminosities of $2.4$, $4.1$, $2.9$, and $5.1\times10^{53}$~erg~s$^{-1}$ in time bins a, b, c, and d. We used the mean of the two bins of each pulse as peak luminosity,
$L_{\rm peak}=3.2\times10^{53}$~erg~s$^{-1}$ for the first pulse and
$4.0\times10^{53}$~erg~s$^{-1}$ for the late pulse. With Eq.~(\ref{eq:ep}), whose normalization is set by the Yonetoku relation,
evaluated at the pulse maximum, the observed peak energy is
$E_{\rm p,obs}\simeq0.49$~MeV in the first pulse and $\simeq0.55$~MeV in the
late one. In the late pulse, which is the one in which the hardening of $\beta$ produces the reordering of the lags, this value is within 30\% of the measured ones, 0.61 and 0.71~MeV in bins~c and~d, so that the prescription is verified where the result is produced. In the first pulse the measured values, 2.23 and 1.15~MeV, are higher by factors of 4.6 and 2.3 (Table~1 of M26). The two are not the same quantity there: the spectrum fitted by M26 is a double smoothly broken power law, with a
low-energy break at $E_{\rm break}=215$~keV in bin~a and $148$~keV in bin~b in
addition to the peak energy, whereas the single Band function adopted here has
one break only, which is an effective break of the one-break representation
rather than the measured $\nu F_\nu$ peak. We do not determine it from the
data, and the first pulse enters our comparison only through a large and
positive $\tau_{14}$. The same applies to the low-energy index, held constant at
$\alpha=-1$, intermediate between the two low-energy slopes of that fit. We adopt
$\Gamma=300\,\exp(-t/5)$. At the luminosity of this burst, three to four times
the reference value of Sect.~\ref{sec:lagsevol}, $\gamma\gamma$ opacity is not
entirely negligible: computed as in Sect.~\ref{sec:tau}, it shortens
$\tau_{14}$ by $0.7\times10^{-2}$~s in the late pulse and by
$0.1\times10^{-2}$~s in the first one. The first pulse is insensitive to
$\Gamma_0$ above 250, and the late-pulse $\tau_{14}$ varies between $3.1$ and
$5.6\times10^{-2}$~s for $\Gamma_0$ between 250 and 400, so that the comparison
with the measured lags does not depend on the particular value adopted. We show
in Sect.~\ref{sec:160625B_gg} that the positive $\tau_{14}$ of the first pulse
requires $\Gamma_0\gtrsim170$. The evolution of $\beta$ is taken from
Table~1 in M26: it decreases from $-2.35$
to $-2.64$ over the first pulse and increases from $-2.82$ to $-2.60$ over the
first 3~s of the late pulse, after which it is constant. The resulting light curves are shown in
Fig.~\ref{fig:GRB160625B_pulses} and the lags are compared with the measured
ones, also from Table~3 of M26, in
Table~\ref{tab:160625B_lags}.

The model reproduces the observed reordering of the lags. When $\beta$ switches
from decreasing to increasing, $\tau_{12}$ and $\tau_{13}$ change only by
$0.8\times10^{-2}$~s, a difference due to the slightly different luminosities of the two pulses, while $\tau_{14}$ drops from $44.3$ to
$4.6\times10^{-2}$~s, so that it goes from being larger than both $\tau_{12}$ and $\tau_{13}$ to being smaller than either. This is  the signature expected from Eq.~(\ref{eq:lag}) and already found in
Table~\ref{tab:values}: the $f_\beta\,\dot b$ term acts almost exclusively on
the widest band pair, leaving the two narrower ones untouched. The change in
$\beta$ required to produce the reordering is modest, only $0.22$ between
bins~c and~d.

We quantify the reordering with the difference $\Delta=\tau_{14}-\tau_{12}$,
which is positive when the high-energy lag is the largest of the three and
negative when it is the smallest. In units of $10^{-2}$~s, $\Delta$ is
$+20\pm8$ in bin~a, $+6\pm6$ in bin~b, $-5\pm3$ in bin~c, and $-3\pm4$ in
bin~d, so that no single bin differs from zero by more than $2.4\sigma$.
Averaging the two bins of each pulse with weights inversely proportional to the
squared uncertainties gives $\Delta=+10.7\pm4.8$ for the first pulse and
$-4.3\pm2.6$ for the late one. The change between the two pulses is therefore
$15\pm5$ in the same units, or $2.8\sigma$; using $\tau_{13}$ in place of
$\tau_{12}$ gives $2.7\sigma$. This is a lower limit on the significance:
$\tau_{12}$ and $\tau_{14}$ are measured against the same band~1 light curve
and are therefore positively correlated, so propagating their uncertainties as
if they were independent overestimates the error on $\Delta$.

The model does not, however, reproduce the individual values of the time lags: $\tau_{13}$ is
overestimated by a factor of three to four, $\tau_{12}$ by up to a factor of
two, and $\tau_{14}$ in the first pulse by a factor of two to three. It also
yields $\tau_{13}/\tau_{12}\simeq2.6$, whereas the observed lags in the two
low-energy band pairs are comparable. This ratio is insensitive to $\alpha$ ($2.5$--$2.6$ for $\alpha$ between $-0.8$
and $-1.2$) but depends on the normalization of $E_{\rm p}$: it is $1.6$ if
$E_{\rm p}$ is halved and $2.8$ if it is doubled. Setting $E_{\rm p}$ to the measured $\nu F_\nu$ peaks, rather than to the effective break, would bring $\tau_{12}$ and $\tau_{13}$ closer to the observed values, but would raise the late-pulse $\tau_{14}$ to about $10\times10^{-2}$~s,
comparable to $\tau_{12}$, so that the reordering would no longer be
reproduced. The ordering of the lags in this burst is thus reproduced only if
the single break of the equivalent one-break spectrum lies below about 1~MeV,
which the Yonetoku normalization satisfies. The break lies in or just below band~2
(150--500~keV), so that a quantitative reproduction of the individual lags would
require a double smoothly broken power-law model with a moving break, which is
beyond the scope of the model adopted here. In our model the difference between $\tau_{12}$ and $\tau_{13}$ arises entirely from the evolution of the peak energy, and the two lags become nearly equal for ${\dot e}_{\rm p}=0$, which would however correspond to intensity-tracking
rather than hard-to-soft evolution \citep{hakkila2011unification}.

The reordering is robust against the low-energy index and the pulse shape: it is
reproduced for $\alpha$ between $-0.5$ and $-1.5$, and stretching the temporal
profile by a factor of three in either direction rescales the lags without
changing their ordering. It depends instead on the timescale over which $\beta$ hardens, which must be
comparable to the rise time of the pulse: the same change in $\beta$ spread
over twice the interval adopted here leaves $\tau_{14}$ above $\tau_{12}$ in
the late pulse. Since the measured values of $\beta$ are averages over time
bins of several seconds, they do not constrain this timescale, and this burst should be regarded as a consistency check on the mechanism rather than a measurement of it. The ordering of $\tau_{14}$ and $\tau_{13}$, which are more widely separated, is reproduced for every combination explored at the Yonetoku normalization.

\begin{table}[t]
\caption{Measured and modeled spectral lags of GRB~160625B.}
\label{tab:160625B_lags}
\renewcommand{\arraystretch}{1.3}
\centering
\small
\setlength{\tabcolsep}{4pt}
\begin{tabular}{lcccc}
\hline\hline
Time bin & $\beta$ & $\tau_{12}$ & $\tau_{13}$ & $\tau_{14}$ \\
(s from trigger) & & ($10^{-2}$ s) & ($10^{-2}$ s) & ($10^{-2}$ s) \\
\hline
\multicolumn{5}{l}{First pulse} \\
a (186--189) & $-2.35$ & $5 \pm 2$ & $6 \pm 2$ & $25 \pm 8$ \\
b (189--192) & $-2.64$ & $7 \pm 3$ & $6 \pm 3$ & $13 \pm 5$ \\
model & $-2.35 \to -2.64$ & 10.0 & 25.5 & 44.3 \\
\noalign{\smallskip}
\hline
\noalign{\smallskip}
\multicolumn{5}{l}{Late pulse} \\
c (192--199) & $-2.82$ & $9 \pm 3$ & $8 \pm 3$ & $4 \pm 1$ \\
d (199--205) & $-2.60$ & $9 \pm 4$ & $9 \pm 5$ & $6 \pm 2$ \\
model & $-2.82 \to -2.60$ & 9.2 & 24.7 & 4.6 \\
\hline
\end{tabular}
\tablefoot{The model uses $z=1.406$, $\Gamma=300\,\exp(-t/5)$, and
$\alpha=-1$, with $L_{\rm peak}=3.2\times10^{53}$~erg~s$^{-1}$ (first pulse)
and $4.0\times10^{53}$~erg~s$^{-1}$ (late pulse), and with $\beta$ evolving
between the values measured in the two bins composing each pulse: over the
whole pulse for the first pulse, and during the first 3~s in the observer
frame for the late pulse, after which it is kept constant.}
\tablebib{Observed lags and high-energy spectral indices from
\citet{maraventano2026time} (M26), their Tables~3 and~1.}
\end{table}

\section{Lags from pair opacity} \label{sec:gammagamma}

In Sect.~\ref{sec:synthetic} the Lorentz factor was kept high enough for the
outflow to be transparent at all the energies of interest, so that the lags were
controlled entirely by the evolution of the spectral parameters: switching the
$\gamma\gamma$ term off changes the lags of Table~\ref{tab:values} by less than
$10^{-4}$~s. We now consider
the situation in which $\gamma\gamma$ pair-production opacity becomes
important and provides a second, independent way of producing negative lags, governed by
the Lorentz factor and the injected power rather than by the spectral evolution.
Unlike the results of Sect.~\ref{sec:synthetic}, which hold for any prompt
emission model, the calculation below requires an assumption on the dissipation
radius.

The two mechanisms also differ in the way they affect the four bands. Spectral
evolution acts on the band ratio, and therefore only on the widest band pair,
leaving the light curves themselves nearly unchanged; pair opacity instead
suppresses the band~4 flux directly, and can distort the shape of the band~4
light curve to the point of displacing its maximum. The two can therefore be
distinguished, in principle, from the high-energy spectrum, which is
exponentially cut off in the second case only.

We first recall the expression for the optical depth (Sect.~\ref{sec:tau}), then
examine separately the effect of decreasing the Lorentz factor at fixed injected
power (Sect.~\ref{sec:vargamma}) and of increasing the injected power at fixed
Lorentz factor (Sect.~\ref{sec:varpower}). Since these two quantities are
probably not independent in real bursts, we then investigate the effect of a
possible correlation between them (Sect.~\ref{sec:gammaL}), and finally use the lags of GRB~160625B to constrain
its Lorentz factor (Sect.~\ref{sec:160625B_gg}).

\begin{figure*}[!ht]
\sidecaption
\includegraphics[width=12cm]{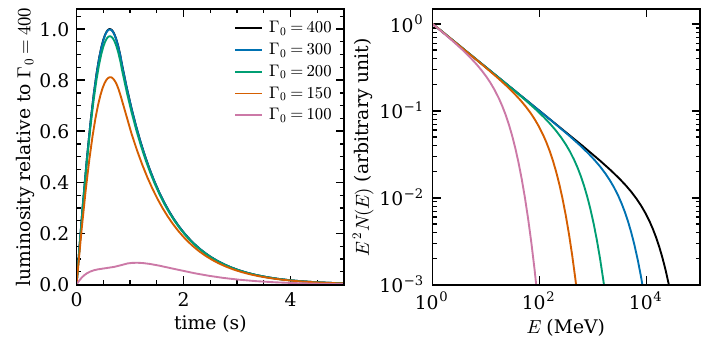}
\caption{Effect of the initial Lorentz factor at fixed injected power. Left: light curves in band~4 (30--100~MeV) for
$\Gamma_0 = 400$ (black), 300 (blue), 200 (green), 150 (orange), and
100 (purple), all normalized to the peak of the $\Gamma_0 = 400$ case, computed adopting
$L_{\rm peak} = 10^{53}$~erg~s$^{-1}$, with $\alpha = -1$ and $\beta = -2.5$
held constant. Right:
corresponding time-integrated $E^2N(E)$ spectra, in arbitrary units, for the
same five values of $\Gamma_0$.}
\label{fig:fixed_gamma_spectrum}
\end{figure*}

\begin{figure}
\centering
\includegraphics[width=\columnwidth]{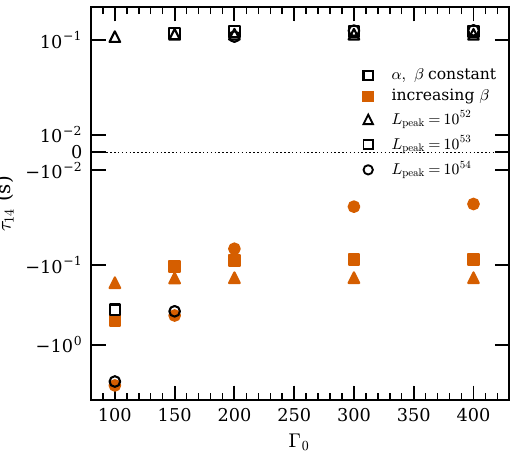}
\caption{Lag $\tau_{14}$ as a function of the initial Lorentz factor, for
$\Gamma_0 = 400$, 300, 200, 150, and 100. Three peak luminosities are shown,
$10^{52}$ (triangles), $10^{53}$ (squares), and $10^{54}$~erg~s$^{-1}$
(circles), for two assumptions on the spectral evolution: $\alpha$ and $\beta$ both constant (open black symbols), and $\alpha$ constant with $\beta$ increasing, i.e., becoming less negative, with $t_\beta=8$~s and capped at $-2.1$ (filled vermillion symbols). In all cases $\alpha_0=-1$ and $\beta_0=-2.5$. Lags are obtained from the difference of the light-curve peak times. The vertical axis is symmetric logarithmic, linear between $\pm0.01$~s, and the dotted line marks $\tau_{14}=0$.}
\label{fig:grb_systematic_lag14}
\end{figure}

\subsection{Optical depth} \label{sec:tau}

A photon of energy $E$ is absorbed by a softer photon of energy $E'$, with
production of an electron--positron pair $\gamma\gamma\to e^+e^-$, when
$E\,E'(1-\cos\theta)\ge2(m_{\rm e}c^2)^2$, $\theta$ being the angle between
their directions, so that a compact emitting region is opaque above a cutoff
energy \citep{lithwick2001lower}. In a relativistically expanding outflow that cutoff depends on the luminosity, on the Lorentz factor $\Gamma$, and on the dissipation radius $R$. As long as the cutoff lies above an
observed energy of 100~MeV it does not affect the lags considered here; if it
moves to lower energies it reshapes the band~4 light curve and can produce
negative lags, provided that the 30--100~MeV band is itself significantly
attenuated.

The Lorentz factor, which played no role in Sect.~\ref{sec:synthetic}, is now
assumed to decrease over the course of the pulse as
\begin{equation}
    \Gamma=\Gamma_0\,\exp(-t/5),
    \label{eq:gamma}
\end{equation}
with $\Gamma_0$ varied between 100 and 400 and a reference value of 300, the
median of the distribution of bulk Lorentz factors derived by
\citet{ghirlanda2018bulk} for a homogeneous circumburst medium. The
decrease is a phenomenological prescription, meant to let the emitting region
expand more slowly than a constant-$\Gamma$ outflow would, and not a property
derived from a dynamical model. Its decay timescale is longer than that of the
peak energy in Eq.~(\ref{eq:ep}), so that over the pulse $\Gamma$ falls by 45\%
while $E_{\rm p}$ falls by 78\%, and the optical depth is governed mainly by the
growth of $R$. The precise functional form is of no importance as long as the
outflow is transparent, where the lags are unchanged even for a constant
$\Gamma$, but it does matter once it becomes opaque: at
$10^{51}$~erg~s$^{-1}$ and $\Gamma_0=40$, holding $\Gamma$ constant raises
$\tau_{14}$ from $-0.77$ to $-0.56$~s. This is discussed in
Sect.~\ref{sec:discussion}.

To assess the impact of pair opacity we estimated the optical depth at a given
source-frame photon energy $E$, following \citet{ravasio2024insights}, as
\begin{equation}
    \tau_{\gamma\gamma}(E) = \sigma_{\rm T}\,\eta(\beta_{\rm e})\,
    \frac{(1-\alpha_{\rm e})(\beta_{\rm e}-1)}{(\beta_{\rm e}-\alpha_{\rm e})}\,
    \left(\frac{L}{4\pi}\right)\,
    \left[\frac{(m_{\rm e} c^2)^2}{E_{\rm p}\,E}\right]^{-\beta_{\rm e}}\,
    \frac{\Gamma^{-2-2\beta_{\rm e}}}{c\,E_{\rm p}\,R}\,,
    \label{eq:taugg}
\end{equation}
here the optical depth always carries the $\gamma\gamma$ subscript, to distinguish it from the spectral lags $\tau_{1j}$. In this expression, $\sigma_{\rm T}$ is the Thomson cross section, $L$ the bolometric
luminosity, $E_{\rm p}$ the peak energy of the spectrum, $\Gamma$ the Lorentz
factor of the jet, $R$ the dissipation radius, and
\begin{equation}
    \alpha_{\rm e}=-(1+\alpha),\quad \beta_{\rm e}=-(1+\beta),\quad
    \eta(\beta_{\rm e}) = \frac{7}{6}\frac{1}{(2+\beta_{\rm e})
    (1+\beta_{\rm e})^{5/3}}\,.
    \label{eq:eta}
\end{equation}

Here $\alpha_{\rm e}$ and $\beta_{\rm e}$ are the indices of the energy spectrum below and above the peak, defined by $F_E\propto E^{-\alpha_{\rm e}}$ and $F_E\propto E^{-\beta_{\rm e}}$, and are not to be confused with the photon indices $\alpha$ and $\beta$ of the Band function. The dimensionless function $\eta(\beta_{\rm e})$ collects the dependence of the
pair-production cross section on the spectrum of the target photons
\citep{svensson1987nonthermal}. Only the high-energy index appears in
it because, in the comoving frame, the photons that can pair-produce with those at the top of band~4 lie well above the peak.

The dissipation radius $R$ depends on the adopted prompt emission model.
Throughout this work the size of the dissipation region is assumed to be set by
the variability timescale $t_{\rm v}$, $R\sim\Gamma^2\,c\,t_{\rm v}$, as in
internal shock models and in the internal-collision-induced magnetic
reconnection and turbulence (ICMART) model \citep{zhang2011internal},
and in the calculations we took $R=2\,\Gamma^2\,c\,t$, with $t$ the time elapsed since the onset of the pulse. This is the standard relation between the radius reached by a shell moving with Lorentz factor $\Gamma$ and the time at which its photons arrive, so that the pulse duration plays here the role of $t_{\rm v}$ and $R$ grows through the pulse instead of being fixed at a single value. This is the only computation in which our results depend on such an assumption, and we quantify below how weak that dependence is.

Since $R\propto\Gamma^{2}$ and $E_{\rm p}\propto L^{1/2}$ from
Eq.~(\ref{eq:yonetoku}), the optical depth scales as
$\tau_{\gamma\gamma}\propto L^{5/4}\,\Gamma^{-7}$ for $\beta=-2.5$. The
dependence on the Lorentz factor is thus extremely steep, while that on the
luminosity is only slightly stronger than linear: reducing $\Gamma$ by a factor of two raises $\tau_{\gamma\gamma}$ as much as increasing $L$ by a factor of about 50. 

Because $\tau_{\gamma\gamma}\propto R^{-1}$ while $\tau_{\gamma\gamma}\propto \Gamma^{-7}$, the Lorentz factor below which the cutoff enters band~4 depends only weakly on the assumed dissipation radius, as $R^{-1/7}$. A radius smaller by an order of magnitude than adopted here would raise that threshold by less than 40\%, from $\Gamma_0\simeq140$ to $\simeq195$ for the luminosity of
Sect.~\ref{sec:160625B_gg} at $z=0$, leaving our conclusions unchanged.
Conversely, for pair opacity to attenuate the LLE band in a burst with
$\Gamma_0\simeq300$, rather than $\simeq100$, $R$ would have to be smaller by a
factor $(300/100)^7\simeq2\times10^3$, that is, of the order of $10^{12}$~cm
instead of $10^{15}$~cm. Radii of that order belong to photospheric models, in
which the present estimate of $\tau_{\gamma\gamma}$ does not apply.

Both $L$ and $R$ rise linearly at the onset of the pulse, as $L\propto t$ in
Eq.~(\ref{eq:pulse}) and $R=2\Gamma^2ct$, so that $\tau_{\gamma\gamma}\propto L/R$ stays bounded for $t\to0$ and the vanishing radius produces no spurious
divergence. At $L_{\rm peak}=10^{53}$~erg~s$^{-1}$ and $\Gamma_0=300$, for instance, $\tau_{\gamma\gamma}$
at 100~MeV, the upper edge of band~4, rises from $3.4\times10^{-3}$ at the onset
to a maximum of $4.8\times10^{-3}$ at $t\simeq0.55$~s. Its maximum value is a
steep function of the Lorentz factor, $6\times10^{-4}$, $5\times10^{-3}$,
$8\times10^{-2}$, $0.6$, and $10.5$ for $\Gamma_0=400$, 300, 200, 150, and 100,
respectively, so that band~4 is only weakly attenuated down to $\Gamma_0=150$
and becomes opaque at $\Gamma_0=100$.

The same geometry sets a lower limit on the Lorentz factor, since the outflow
must be transparent to electron scattering at the dissipation radius. With
$R_{\rm ph}=\sigma_{\rm T}\dot E/(8\pi m_{\rm p}c^3\Gamma^3)$, where $\dot E$ is
the kinetic power, the condition $R>R_{\rm ph}$ reads
\begin{equation}
    \Gamma>\Gamma_{\rm ph}=\left[\frac{\sigma_{\rm T}\dot E}
    {16\pi m_{\rm p}c^4\,t}\right]^{1/5}\,.
    \label{eq:photosphere}
\end{equation}
At the pulse maximum and for a radiative efficiency of order unity,
$\Gamma_{\rm ph}\simeq70$ for the reference case of Sect.~\ref{sec:lagsevol}
and $\simeq90$ for GRB~160625B, well below the values adopted there, and the
margin survives an efficiency as low as 1\%.

\subsection{Varying the Lorentz factor at fixed injected power} \label{sec:vargamma}

We first kept the injected power fixed at $L_{\rm peak}=10^{53}$~erg~s$^{-1}$, with
$\alpha=-1$ and $\beta=-2.5$ held constant, and progressively decreased the
initial Lorentz factor. The resulting band~4 light curves and time-integrated
spectra are shown in Fig.~\ref{fig:fixed_gamma_spectrum}. For $\Gamma_0\ge200$
pair opacity is negligible: the light curve is unaffected and the lag stays at
$\tau_{14}\simeq13\times10^{-2}$~s. At $\Gamma_0=150$ the peak flux in band~4 is
reduced by about 20\%, but the shape of the light curve changes little and the
lag decreases only slightly, to $12\times10^{-2}$~s. At $\Gamma_0=100$ the
cutoff of the time-integrated spectrum has moved down to about 80~MeV, that is, inside band~4. The high-energy emission is then suppressed by an order of magnitude, and the suppression is
strongest at early times, when the comoving photon density is highest: the
rising part of the band~4 pulse is suppressed, its maximum is displaced from $0.6$
to $1.1$~s, and the lag becomes negative, $\tau_{14}=-37\times10^{-2}$~s.
Fig.~\ref{fig:grb_systematic_lag14} summarizes $\tau_{14}$ as a function of
$\Gamma_0$ for three peak luminosities, both for constant spectral indices and
for a hardening $\beta$. The Lorentz factor below which pair opacity takes over, marked by the abrupt drop of the lag, is the same in the two cases, whereas the spectral evolution only sets the value of the lag in the transparent regime, where it is already negative when $\beta$ hardens.

The transition is abrupt, as expected from the steep dependence of
$\tau_{\gamma\gamma}$ on $\Gamma$ found in Sect.~\ref{sec:tau}: reducing
$\Gamma_0$ from 150 to 100 increases the optical depth by a factor
$(3/2)^{7}\simeq17$, which is enough to move the cutoff from above 100~MeV to
inside band~4. The lag not only changes sign but grows in magnitude by a factor
of three. This behavior is qualitatively different from that produced by
spectral evolution: there the light curves keep their shape and only their
relative timing changes, whereas here the band~4 pulse is itself reshaped, and
the effect is accompanied by a cutoff that moves by more than two decades in
energy across the range of $\Gamma_0$ considered (right panel of
Fig.~\ref{fig:fixed_gamma_spectrum}).

\subsection{Varying the injected power at fixed Lorentz factor} \label{sec:varpower}

\begin{figure}[!ht]
\centering
\includegraphics[width=\columnwidth]{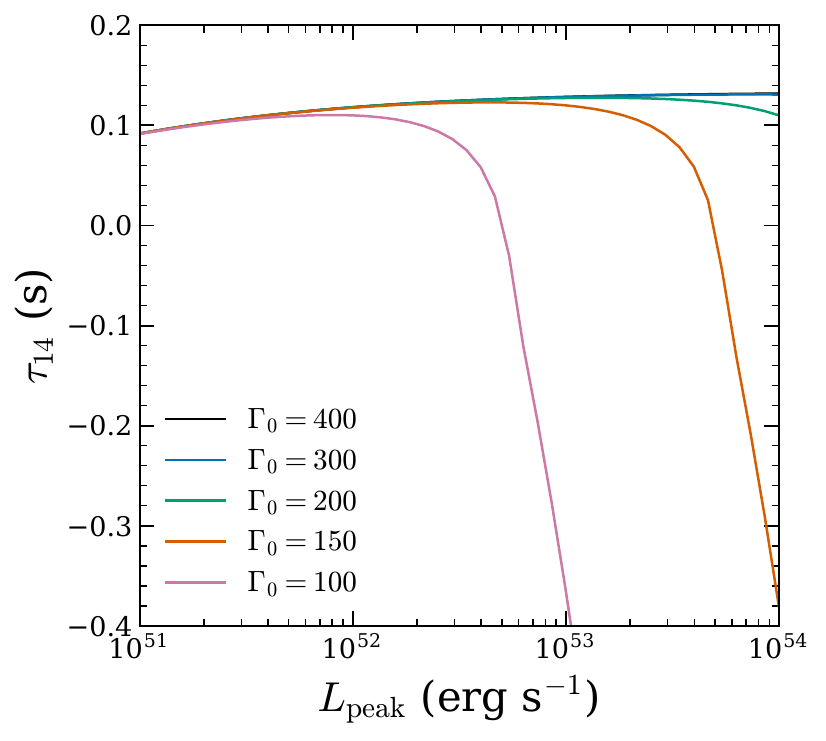}
\caption{Lag $\tau_{14}$ as a function of the peak luminosity, from $10^{51}$ to
$10^{54}$~erg~s$^{-1}$, for five fixed values of the initial Lorentz factor:
$\Gamma_0 = 400$ (black), 300 (blue), 200 (green), 150 (orange), and
100 (purple); the first two overlap over the whole range. The spectral indices
are held constant at $\alpha = -1$ and $\beta = -2.5$. Lags are obtained from
the difference of the light-curve peak times. The $\Gamma_0 = 100$ curve
continues below the lower limit of the frame, reaching
$\tau_{14} \simeq -2.9$~s at $L_{\rm peak} = 10^{54}$~erg~s$^{-1}$ (see
Fig.~\ref{fig:grb_systematic_lag14}).}
\label{fig:lpeak_extended_4gamma}
\end{figure}

We then proceeded in the opposite direction, keeping the Lorentz factor fixed and increasing the injected power. Fig.~\ref{fig:lpeak_extended_4gamma} shows
$\tau_{14}$ as a function of $L_{\rm peak}$ between $10^{51}$ and
$10^{54}$~erg~s$^{-1}$, for five values of $\Gamma_0$, with the spectral indices
again held constant. For $\Gamma_0=400$, 300, and 200 the lag stays between
$0.09$ and $0.13$~s over the whole range: the optical depth grows as
$L_{\rm peak}^{5/4}$, but starts from a value low enough that three decades in
luminosity are not sufficient to bring the cutoff into band~4. For
$\Gamma_0=150$ the lag turns over and crosses zero near
$5\times10^{53}$~erg~s$^{-1}$, reaching $-0.38$~s at $10^{54}$~erg~s$^{-1}$,
while for $\Gamma_0=100$ the same reversal occurs at a luminosity an order of
magnitude lower, near $5\times10^{52}$~erg~s$^{-1}$, the lag then continuing to
decrease beyond the lower limit of the figure.

The threshold luminosity for negative lags is thus a very steep function of the
Lorentz factor. We find that it scales as $L_{\rm thr}\propto\Gamma_0^{5.6}$
for $60\le\Gamma_0\le200$, in agreement with the value expected if the reversal
occurs at a fixed $\tau_{\gamma\gamma}$: from
$\tau_{\gamma\gamma}\propto L^{5/4}\,\Gamma^{-7}$ (Sect.~\ref{sec:tau}) one
obtains $L_{\rm thr}\propto\Gamma_0^{28/5}=\Gamma_0^{5.6}$. Increasing the
injected power is therefore a far less efficient way of producing negative lags
than decreasing the Lorentz factor: a burst can be extremely luminous and still
show a positive $\tau_{14}$, provided its Lorentz factor is high enough. The
threshold is set primarily by $\Gamma_0$, and only secondarily by $L_{\rm peak}$.

\subsection{Varying both: the $\Gamma$--$L$ correlation} \label{sec:gammaL}

The two previous subsections treated $\Gamma_0$ and $L_{\rm peak}$ as independent
parameters. There is however good evidence that the Lorentz factor increases
with the burst luminosity \citep{ghirlanda2018bulk}, which couples the two. We therefore repeated the calculation imposing $\Gamma_0\propto L^{x}$, where $L$ is here the peak luminosity, with two values of the index suggested by the data, $x=1/4$ and $x=1/2$, both normalized to the reference values $\Gamma_0=300$ and
$L_0=10^{53}$~erg~s$^{-1}$ adopted above, so that the two relations differ only in how
$\Gamma_0$ scales away from that point. The spectral indices are again held
constant.

Imposing the correlation reverses the trend found in
Sect.~\ref{sec:varpower}, where the most luminous bursts were the most absorbed.
With $\tau_{\gamma\gamma}\propto L^{5/4}\,\Gamma^{-7}$ and $\Gamma\propto L^{x}$
one obtains $\tau_{\gamma\gamma}\propto L^{5/4-7x}$, so that the optical depth
becomes independent of luminosity for $x=5/28\simeq0.18$ and decreases with
increasing luminosity for any steeper relation. Both values adopted here are steeper than this threshold, as is the whole range measured by \citet{ghirlanda2018bulk}. Pair absorption is therefore strongest in the faintest bursts and weakest in the brightest ones, the opposite of what one would conclude by varying $L_{\rm peak}$ alone.

\begin{figure*}[!ht]
\centering
\includegraphics[width=\textwidth]{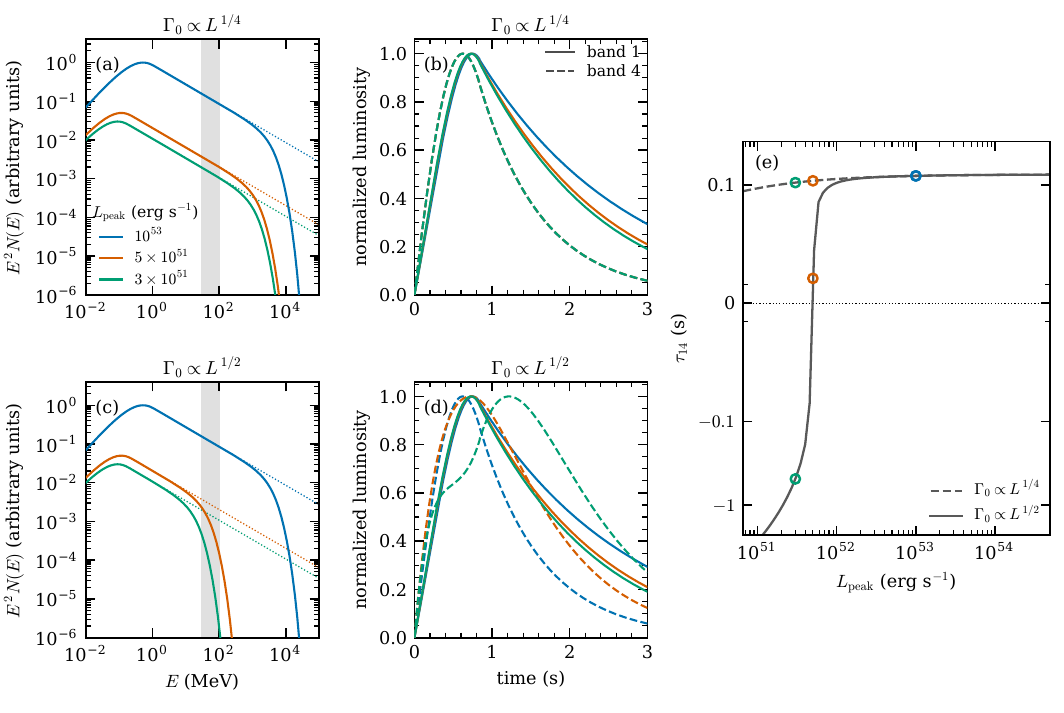}
\caption{Effect of pair opacity when the initial Lorentz factor is tied to the
peak luminosity. All panels assume $\alpha=-1$ and $\beta=-2.5$ held constant,
and $z=0$. The top row uses $\Gamma_0\propto L^{1/4}$ and the bottom row
$\Gamma_0\propto L^{1/2}$, both normalized to $\Gamma_0=300$ at
$10^{53}$~erg~s$^{-1}$. Both rows use the same three peak luminosities,
$10^{53}$ (blue), $5\times10^{51}$ (vermillion) and $3\times10^{51}$~erg~s$^{-1}$
(bluish green), so that they differ only through $\Gamma_0$, which is 300, 142
and 125 in the top row and 300, 67 and 52 in the bottom row. Panels (a) and (c):
time-integrated $E^2N(E)$ spectra, all six sharing a single normalization. Solid
lines include pair opacity and dotted lines are the same spectra computed
without it; the shaded strip is band~4. Panels (b) and (d): light curves in
band~1 (solid) and band~4 (dashed), each normalized to its own maximum; in
panel~(b) the three dashed curves nearly coincide, pair opacity being negligible
in all three cases. The lag $\tau_{14}$ is the horizontal distance between the
two maxima of the same color, and is negative when the dashed curve peaks later.
Panel (e):
$\tau_{14}$ against peak luminosity for $\Gamma_0\propto L^{1/4}$ (dashed) and
$\Gamma_0\propto L^{1/2}$ (solid); the two curves are indistinguishable above
$10^{52}$~erg~s$^{-1}$. Circles mark the luminosities of the other panels. The
vertical axis is symmetric-logarithmic, linear between $\pm0.05$~s, and the
dotted line marks $\tau_{14}=0$.}
\label{fig:gammaL14_spectrum}
\end{figure*}

The numerical results are shown in Fig.~\ref{fig:gammaL14_spectrum}. For
$x=1/4$ the dependence is weak, $\tau_{\gamma\gamma}\propto L^{-1/2}$: down to
$3\times10^{51}$~erg~s$^{-1}$ the cut-off falls only from 3.6 to 1.1~GeV, at
least 99\% of band~4 is transmitted (panel~a), the band-4 light curves keep
peaking before those of band~1 (panel~b), and $\tau_{14}$ stays positive across
the whole range, between $0.13$ and $0.11$~s (panel~e). For $x=1/2$ the
dependence is much steeper, $\tau_{\gamma\gamma}\propto L^{-9/4}$. At
$5\times10^{51}$~erg~s$^{-1}$ the cut-off has already fallen to 40~MeV, inside
the band, 30\% of band~4 survives, and the two peaks nearly coincide. At
$3\times10^{51}$~erg~s$^{-1}$, where the relation gives $\Gamma_0=52$, the
cut-off lies at 19~MeV, below the whole band, and only 4\% of band~4 survives
at the pulse maximum (panel~c): the emission is suppressed while the outflow is
still compact and emerges only as it expands, so that the band-4 peak is
delayed to 1.22~s and $\tau_{14}=-0.49$~s (panel~d). The lag crosses zero at
$L_0\simeq5\times10^{51}$~erg~s$^{-1}$ and is positive above it.

The same luminosities also bring the outflow close to its own photosphere:
Eq.~(\ref{eq:photosphere}) gives $\Gamma_{\rm ph}\simeq34$ at
$3\times10^{51}$~erg~s$^{-1}$ for a radiative efficiency of unity, against
$\Gamma=45$ in the model, and the condition is already violated for an
efficiency of 10\%. The regime in which pair opacity reverses the sign of
$\tau_{14}$ is therefore also the regime in which the outflow would be opaque to
electron scattering.

Negative lags from pair opacity in a single-component spectrum are therefore
either absent, if $\Gamma\propto L^{1/4}$, or confined to bursts fainter than
about $5\times10^{51}$~erg~s$^{-1}$, if $\Gamma\propto L^{1/2}$. In neither case
can the mechanism account for the negative lags that are actually measured,
although for different reasons. For $x=1/4$ negative lags never occur; for
$x=1/2$ they appear only below $\simeq5\times10^{51}$~erg~s$^{-1}$, a luminosity
at which a lag could not be measured in the first place, since the LAT primarily
detects the brightest GBM bursts \citep{ajello2019decade}, and
locating the peak of the band~4 light curve requires a sufficient number of
photons above 30~MeV: it is for this reason that the sample of
\citet{maraventano2025high} was restricted to bursts detected above $8\sigma$ in
the LLE band. The regime in which pair opacity reshapes the band~4 light curve
and the regime in which $\tau_{14}$ can be measured are thus mutually exclusive, and that regime is in any case excluded by Eq.~(\ref{eq:photosphere}). Among the mechanisms considered here, this leaves spectral evolution as the only viable one for producing negative lags (Sect.~\ref{sec:lagsevol}). 

We note finally that in the strongly absorbed cases the band~4 light curve becomes double-peaked, so that the lag derived from the peak times depends on
which of the two maxima dominates; a cross-correlation analysis would return an intermediate value. This affects the precise value of $\tau_{14}$ in the most absorbed models, but not the conclusion above, which rests on the sign of the lag and on the luminosity range where the reversal occurs.

\subsection{The Lorentz factor of GRB~160625B} \label{sec:160625B_gg}

All the lags measured in \object{GRB 160625B}, including $\tau_{14}$, are
positive, which places a lower limit on the Lorentz factor of the outflow. For
the first pulse, with $z=1.406$, $L_{\rm peak}=3.2\times10^{53}$~erg~s$^{-1}$
(Sect.~\ref{sec:160625B}), and constant spectral indices, $\alpha=-1$ and
$\beta=-2.5$, our model gives $\tau_{14}=-0.82$~s for $\Gamma_0=150$ and
$0.14$~s for $\Gamma_0=175$. The lag turns positive at $\Gamma_0\simeq170$ and
saturates at $0.30$~s for $\Gamma_0\gtrsim250$ ($0.26$~s for $\Gamma_0=200$).
Using the luminosities of the individual bins,
$2.4$--$5.1\times10^{53}$~erg~s$^{-1}$, the zero crossing moves between
$\Gamma_0\simeq160$ and $180$, and it is $\simeq160$ if $\beta$ evolves as in
Sect.~\ref{sec:160625B}. The observed positive $\tau_{14}$ therefore requires
$\Gamma_0\gtrsim170$, well below the value of $300$ adopted in Sect.~\ref{sec:160625B}. For that value the cutoff remains above the LLE band
and pair opacity changes the lags by less than $10^{-2}$~s, so that they are set
by spectral evolution alone. This limit depends only weakly on the normalization
adopted for $\tau_{\gamma\gamma}$: since $\tau_{\gamma\gamma}\propto\Gamma^{-7}$
once $R\propto\Gamma^2$ is inserted, a change in the normalization by a factor
$f$ shifts the threshold Lorentz factor by $f^{1/7}$. The expression of
\citet{hascoet2012fermi}, adopted in M26, which also accounts for the anisotropy of the
radiation field in the comoving frame and is therefore less constraining, would
move $\Gamma_0\gtrsim170$ by at most a few tens of percent, and does not affect
the comparison with Appendix~A of M26.

The lower limit set by the positive sign of $\tau_{14}$, $\Gamma_0\gtrsim170$, is
more restrictive than it would be for a nearby burst of the same
luminosity. The observed 30--100~MeV band corresponds to 72--241~MeV in the
source frame, where the optical depth to pair production is substantially
higher, so that the threshold Lorentz factor above which $\tau_{14}$ remains
positive increases with redshift at fixed luminosity: for the luminosity of the
first pulse it is $\Gamma_0\simeq140$ at $z=0$, $170$ at $z=1.406$, and $190$ at
$z=3$. This is worth keeping in mind when comparing bursts at different
distances, since a given value of $\Gamma_0$ does not correspond to the same
degree of attenuation in the observed high-energy band.

The two mechanisms discussed in this work would also have acted in the same
direction here. Had $\Gamma_0$ been 150 instead of 300, pair opacity alone would
have driven $\tau_{14}$ to $-0.8$~s, and spectral evolution, which changes
$\tau_{14}$ by at most a few $10^{-1}$~s, could not have restored the positive
value of $0.25$~s measured in bin~a. The positive lags of the first pulse
therefore constrain the Lorentz factor independently of any assumption on the
evolution of the spectral indices, but not of the assumed dissipation radius.

From the high-energy cutoff of the time-resolved spectra, and with the same
prescription for the dissipation radius adopted here, M26 obtain
$\Gamma\simeq120\pm12$ in bin~a and $\simeq230\pm12$ in bin~c, with lower limits
of about 250 in bins~b and~d. Our limit, $\Gamma_0\gtrsim170$, is consistent with
all of these except the value in bin~a, although our $\Gamma_0$ is the Lorentz
factor at pulse onset and, with $\Gamma$ decreasing as in Eq.~(\ref{eq:gamma}),
$\Gamma_0=170$ corresponds to an average of about 150 over that bin. 

\section{Discussion} \label{sec:discussion}

The lag $\tau_{14}$ between the GBM and LLE bands is governed by the evolution
of the high-energy spectral index. Within spectral evolution, a hardening
$\beta$ is the only way of bringing $\tau_{14}$ below the two low-energy lags,
because $|f_\beta|$ dominates only for a band pair separated by two and a half
decades in energy (Appendix~\ref{sec:link} and Sect.~\ref{sec:lagsevol}). Within a
single event, GRB~160625B provides such a test: the model reproduces the
observed reordering of the lags, although not their individual values
(Sect.~\ref{sec:160625B}).

Pair opacity provides an independent route to negative lags, but only under
restrictive conditions: once the $\Gamma$--$L$ correlation is imposed,
absorption is strongest in the faintest bursts (Sect.~\ref{sec:gammaL}). The
events that would show pair-opacity negative lags are therefore outliers of
the $\Gamma$--$L$ correlation rather than simply faint bursts, and the deficit
required is substantial: at $L_{\rm peak}=10^{53}$~erg~s$^{-1}$ the relation adopted in
Sect.~\ref{sec:gammaL} gives $\Gamma_0=300$, whereas negative lags require
$\Gamma_0\lesssim100$, a factor of about three below the correlation.

The two mechanisms are thus both weakest in the brightest bursts, through the Yonetoku relation in one case and through the $\Gamma$--$L$ correlation in the other. In bright LLE-detected bursts pair opacity is therefore not expected to be the origin of a negative $\tau_{14}$, whereas a hardening $\beta$ can still reduce $\tau_{14}$ below the two low-energy lags, and even make it negative, but only by a few $10^{-2}$~s at $L_{\rm peak}\sim10^{54}$~erg~s$^{-1}$.

The term of comparison is provided by M25, who measured the lags between the
same four bands adopted here for 70
GRBs from the LLE catalog. The lags within the GBM range are positive in 76\% of
the cases, as expected from hard-to-soft spectral evolution, whereas those
between the 10--100~keV and 30--100~MeV bands are split almost evenly, with 40\%
positive and 37\% negative. M25 associate the negative values with LLE spectra
harder than the extrapolation of the GBM high-energy power law, and interpret
them as the signature of a delayed high-energy component. Their lags are observed
quantities, corrected neither for redshift nor for the corresponding shift of the
energy bands, and only a few bursts of the sample have a measured redshift.

\begin{figure}
\centering
\includegraphics[width=\columnwidth]{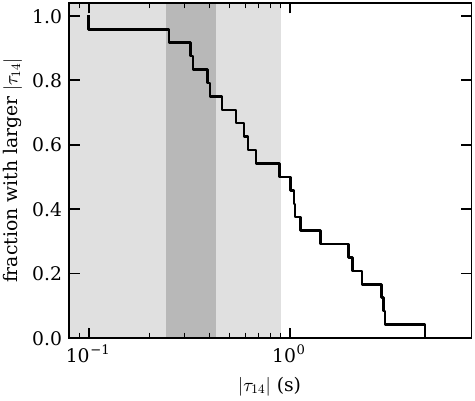}
\caption{Negative spectral lags of the LLE sample of
M25 compared with the model. The curve is the fraction
of the 24 bursts with a lag significantly negative at $2\sigma$ whose
$|\tau_{14}|$ exceeds the value on the abscissa. The light shaded area is the
range accessible to a hardening $\beta$ under the assumptions most favorable
to it, $L_{\rm peak}=10^{52}$~erg~s$^{-1}$ and $z=3$; the darker band is the range obtained
for $L_{\rm peak}=10^{53}$~erg~s$^{-1}$ and $z=1$--2. Both are computed by evaluating the
model at the quoted redshift, so that the shift of the observed bands to higher
source-frame energies is included.}
\label{fig:lag_distribution}
\end{figure}

Fig.~\ref{fig:lag_distribution} compares this expectation with the negative
$\tau_{14}$ of the LLE sample of M25. Redshifts are available for only a few of these bursts, so rather than placing each of them in luminosity, we computed the predicted lag in the observer frame and adopted the combination of parameters most favorable to a spectral-evolution origin, namely the lowest luminosity plausible for an LLE detection, $10^{52}$~erg~s$^{-1}$,
and a redshift as high as $z=3$. The amplitude then grows faster than the
$(1+z)$ time dilation alone, because the observed bands correspond to higher
source-frame energies, where $|f_\beta|$ is larger, but it still does not exceed
$|\tau_{14}|\simeq0.9$~s, a value that 12 of the 24 bursts with a significantly
negative lag exceed. For the more representative combination
$L_{\rm peak}=10^{53}$~erg~s$^{-1}$ and $z=1$--2 the limit falls to $0.24$--$0.43$~s,
exceeded by 18 to 23 of them, and five of the seven bursts of known redshift
exceed the limit computed at their own redshift. These events therefore require
the delayed emergence of a distinct high-energy component, as already suggested
on observational grounds by M26.

The limit scales linearly with $t_{\rm p}/|{\cal C}|$, and is therefore not an
absolute one. Expressed as a fraction of the pulse duration, which is
independent of both the duration itself and the reference frame, spectral
evolution cannot produce $|\tau_{14}|$ larger than $0.077\,t_{\rm p}$ under the
most favorable assumptions, or $0.040\,t_{\rm p}$ for the representative
combination. Reproducing the measured lags would therefore require pulses
between 1 and 61~s, with a median of 12~s, whereas the pulse durations measured
by M25, available for 16 bursts of the sample, range from 1.0 to 10.5~s with a
median of 4.8~s: 13 of the 24 bursts would need a pulse longer than the longest
one measured in the whole sample, and 20 of them longer than the median. Three
of the 24 have a pulse duration of their own, giving
$|\tau_{14}|/t_{\rm p}=0.08\pm0.03$, $0.18\pm0.08$, and $0.92\pm0.26$, the last
of which exceeds the limit by $3.2\sigma$. The comparison is in any case
approximate: the model lags are differences between
the peak times of a single pulse, whereas the measured ones come from the
cross-correlation of light curves that may contain several pulses
(Appendix~\ref{sec:link}).

Testing these conclusions requires more lag measurements across the GBM--LLE
range, where the sample of bursts with simultaneous broadband coverage and a
well-characterized spectral evolution remains small. The two mechanisms are in
principle distinguishable in the data, for the reasons given at the beginning
of Sect.~\ref{sec:gammagamma}. A further constraint could come from bursts with
a directly measured Lorentz factor, for which the cutoff predicted by
Eq.~(\ref{eq:taugg}) can be compared with the observed spectrum.

The present approach has limitations, the main one being the use of a single
Band function. We do not treat separately the high-latitude emission from the
curved shell, which delays and redshifts the photons emitted at angles
increasingly offset from the line of sight \citep{peng2011spectral,
uhm2016evidence}. Since the luminosity and the peak energy are prescribed
phenomenologically rather than derived from a radiation model, their decay
already absorbs whatever produces it, high-latitude emission included, although
a superposition of differently boosted spectra is not strictly a Band function
with a single peak energy. The pair-opacity results, finally, rest on the
assumption
$R\simeq2\Gamma^2ct$ for the dissipation radius, appropriate for internal
shocks or ICMART-type models, though with the weak $R^{-1/7}$ dependence
quantified in Sect.~\ref{sec:tau}; the conclusions on spectral evolution do not depend on it.

\section{Conclusions} \label{sec:conclusions}

We have investigated the origin of negative spectral lags between the GBM and
LLE bands in a single-component spectrum, using a single-pulse model in which
the luminosity, the peak energy, the spectral indices, and the Lorentz factor
evolve with time. Our main results are the following.

\begin{itemize}
\item Without pair opacity, the lags between the three lowest bands are almost
independent of the spectral indices, while the lag $\tau_{14}$ between the
lowest- and highest-energy bands is governed by the evolution of $\beta$: it
varies by $0.4$~s between a steepening and a hardening $\beta$, and a hardening
$\beta$ can make it negative. The low-energy index $\alpha$ changes any lag by about $1\times10^{-2}$~s.

\item An evolution of $\beta$ toward less negative values reproduces the
reordering of the lags measured in GRB~160625B between the first and the late pulse, significant at $2.8\sigma$, with a change in $\beta$ of only $0.22$,
although it does not reproduce their individual values.

\item The negative lag produced by a hardening $\beta$ decreases in magnitude
with luminosity, from $-14.4\times10^{-2}$~s at $10^{52}$~erg~s$^{-1}$ to
$-3.1\times10^{-2}$~s at $10^{54}$~erg~s$^{-1}$.

\item Pair opacity gives negative lags only for low Lorentz factors, with a
threshold luminosity $L_{\rm thr}\propto\Gamma_0^{28/5}$. Once $\Gamma$ is tied to the luminosity, negative lags never occur for
$\Gamma\propto L_{\rm peak}^{1/4}$ and appear only below
$5\times10^{51}$~erg~s$^{-1}$ for $\Gamma\propto L_{\rm peak}^{1/2}$, so they are not expected in bursts bright enough for LLE detection. This result assumes $R=2\,\Gamma^2\,c\,t$ for the dissipation radius, on whose normalization the threshold Lorentz factor depends only as the $-1/7$ power; the results on spectral evolution do not depend on it.

\item Half of the bursts with a significantly negative $\tau_{14}$ in the LLE
sample of M25 have lags larger in magnitude than a
hardening $\beta$ can produce under the most favorable assumptions on
luminosity and redshift.

\item The positive $\tau_{14}$ of GRB~160625B implies $\Gamma_0\gtrsim170$, a
limit that increases with redshift and agrees with the Lorentz factors that M26 derive for the same burst from the high-energy cutoff, except in the first time bin.

\end{itemize}

We conclude that pair opacity in a single-component spectrum is unlikely to
explain the negative lags observed in bright LLE-detected bursts, and that a
hardening high-energy index can account only for small negative lags in such
bursts; the largest ones more likely require a distinct high-energy component.

\begin{acknowledgements}
CM acknowledges  support from the Italian Space Agency, through contract ASI n. 2025-5-U.0: “Gamma-ray bursts: a probe of multi-messenger and extreme Astrophysics". C.M. is also grateful to the Institut d'astrophysique de Paris (IAP) for its warm hospitality during the course of this project.
\end{acknowledgements}

\bibliographystyle{aa} 
\bibliography{aa64477-26} 

@article{maraventano2025high,
  title={High energy time lags of gamma-ray bursts},
  author={Maraventano, C and Ghirlanda, G and Nava, L and Di Salvo, T and Leone, W and Iaria, R and Burderi, L and Tsvetkova, A},
  journal={\aap},
  volume={697},
  pages={A161},
  year={2025},
  publisher={EDP Sciences}
}

@article{ravasio2024insights,
  title={Insights into the physics of gamma-ray bursts from the high-energy extension of their prompt emission spectra},
  author={Ravasio, ME and Ghirlanda, G and Ghisellini, G},
  journal={\aap},
  volume={685},
  pages={A166},
  year={2024},
  publisher={EDP Sciences}
}

@ARTICLE{peterson1998uncertainties,
       author = {{Peterson}, Bradley M. and {Wanders}, Ignaz and {Horne}, Keith and {Collier}, Stefan and {Alexander}, Tal and {Kaspi}, Shai and {Maoz}, Dan},
        title = "{On Uncertainties in Cross-Correlation Lags and the Reality of Wavelength-dependent Continuum Lags in Active Galactic Nuclei}",
      journal = {\pasp},
         year = 1998,
        month = jun,
       volume = {110},
       number = {748},
        pages = {660-670},
          doi = {10.1086/316177},
archivePrefix = {arXiv},
       eprint = {astro-ph/9802103},
 primaryClass = {astro-ph},
       adsurl = {https://ui.adsabs.harvard.edu/abs/1998PASP..110..660P}
}

@article{lithwick2001lower,
  title={Lower limits on Lorentz factors in gamma-ray bursts},
  author={Lithwick, Yoram and Sari, Re'em},
  journal={\apj},
  volume={555},
  number={1},
  pages={540},
  year={2001},
  publisher={IOP Publishing}
}

@article{hascoet2012fermi,
  title={Do Fermi Large Area Telescope observations imply very large Lorentz factors in gamma-ray burst outflows?},
  author={Hasco{\"e}t, R and Daigne, F and Mochkovitch, R and Vennin, Vincent},
  journal={\mnras},
  volume={421},
  number={1},
  pages={525--545},
  year={2012},
  publisher={Blackwell Publishing Ltd Oxford, UK}
}

@article{norris2000connection,
  title={Connection between Energy-dependent Lags and Peak Luminosity in Gamma-Ray Bursts},
  author={Norris, JP and Marani, GF and Bonnell, JT},
  journal={\apj},
  volume={534},
  number={1},
  pages={248},
  year={2000},
  publisher={IOP Publishing}
}

@article{hafizi2007time,
  title={Is the time lag-luminosity relation of gamma-ray bursts a consequence of the Amati relation?},
  author={Hafizi, Mimoza and Mochkovitch, Robert},
  journal={\aap},
  volume={465},
  number={1},
  pages={67--70},
  year={2007},
  publisher={EDP Sciences}
}

@article{hascoet2011consequences,
  title={Consequences of the gamma-gamma attenuation in GRBs: a detailed study},
  author={Hasco{\"e}t, R and Daigne, F and Mochkovitch, R and Vennin, V},
  journal={arXiv e-prints},
  year={2011},
  eprint={1110.6313},
  archivePrefix={arXiv},
  primaryClass={astro-ph.HE}
}

@article{bovsnjak2009prompt,
  title={Prompt high-energy emission from gamma-ray bursts in the internal shock model},
  author={Bo{\v{s}}njak, {\v{Z}} and Daigne, F and Dubus, G},
  journal={\aap},
  volume={498},
  number={3},
  pages={677--703},
  year={2009},
  publisher={EDP Sciences}
}

@article{ghirlanda2018bulk,
  title={Bulk Lorentz factors of gamma-ray bursts},
  author={Ghirlanda, Giancarlo and Nappo, F and Ghisellini, Gabriele and Melandri, Andrea and Marcarini, G and Nava, Lara and Salafia, Om Sharan and Campana, Sergio and Salvaterra, Ruben},
  journal={\aap},
  volume={609},
  pages={A112},
  year={2018},
  publisher={EDP Sciences}
}

@article{zhang2011internal,
  title={The internal-collision-induced magnetic reconnection and turbulence (ICMART) model of gamma-ray bursts},
  author={Zhang, Bing and Yan, Huirong},
  journal={\apj},
  volume={726},
  number={2},
  pages={90},
  year={2011},
  publisher={The American Astronomical Society}
}

@article{norris2005long,
  title={Long-lag, wide-pulse gamma-ray bursts},
  author={Norris, Jay P and Bonnell, Jerry T and Kazanas, Demosthenes and Scargle, Jeffrey D and Hakkila, Jon and Giblin, Timothy W},
  journal={\apj},
  volume={627},
  number={1},
  pages={324},
  year={2005},
  publisher={IOP Publishing}
}

@article{hakkila2007gamma,
  title={A gamma-ray burst database of BATSE spectral lag and internal luminosity function values},
  author={Hakkila, Jon and Giblin, Timothy W and Young, Kevin C and Fuller, Stephen P and Peters, Christopher D and Nolan, Chris and Sonnett, Sarah M and Haglin, David J and Roiger, Richard J},
  journal={\apjs},
  volume={169},
  number={1},
  pages={62},
  year={2007},
  publisher={IOP Publishing}
}

@article{ukwatta2010spectral,
  title={Spectral lags and the lag--luminosity relation: an investigation with Swift BAT gamma-ray bursts},
  author={Ukwatta, TN and Stamatikos, M and Dhuga, KS and Sakamoto, T and Barthelmy, SD and Eskandarian, A and Gehrels, N and Maximon, LC and Norris, JP and Parke, WC},
  journal={\apj},
  volume={711},
  number={2},
  pages={1073},
  year={2010},
  publisher={IOP Publishing}
}

@article{bernardini2015comparing,
  title={Comparing the spectral lag of short and long gamma-ray bursts and its relation with the luminosity},
  author={Bernardini, Maria Grazia and Ghirlanda, Giancarlo and Campana, Sergio and Covino, Stefano and Salvaterra, Ruben and Atteia, J-L and Burlon, Davide and Calderone, GIORGIO and D'Avanzo, Paolo and D'Elia, Valerio and others},
  journal={\mnras},
  volume={446},
  number={2},
  pages={1129--1138},
  year={2015},
  publisher={Oxford University Press}
}

@article{norris2006short,
  title={Short gamma-ray bursts with extended emission},
  author={Norris, Jay P and Bonnell, Jerry T},
  journal={\apj},
  volume={643},
  number={1},
  pages={266},
  year={2006},
  publisher={IOP Publishing}
}

@article{ackermann2013multiwavelength,
  title={Multiwavelength observations of GRB 110731A: GeV emission from onset to afterglow},
  author={Ackermann, Markus and Ajello, M and Asano, K and Baldini, Luca and Barbiellini, G and Baring, MG and Bastieri, D and Bellazzini, R and Blandford, RD and Bonamente, Emanuele and others},
  journal={\apj},
  volume={763},
  number={2},
  pages={71},
  year={2013},
  publisher={IOP Publishing}
}

@article{ajello2019decade,
  title={A decade of gamma-ray bursts observed by Fermi-LAT: the second GRB catalog},
  author={Ajello, M and Arimoto, M and Axelsson, Magnus and Baldini, L and Barbiellini, G and Bastieri, D and Bellazzini, R and Bhat, PN and Bissaldi, E and Blandford, RD and others},
  journal={\apj},
  volume={878},
  number={1},
  pages={52},
  year={2019},
  publisher={IOP Publishing}
}

@ARTICLE{band1997gamma,
       author = {{Band}, David L.},
        title = "{Gamma-Ray Burst Spectral Evolution through Cross-Correlations of Discriminator Light Curves}",
      journal = {\apj},
         year = 1997,
        month = sep,
       volume = {486},
       number = {2},
        pages = {928-937},
          doi = {10.1086/304566},
archivePrefix = {arXiv},
       eprint = {astro-ph/9704206},
 primaryClass = {astro-ph},
       adsurl = {https://ui.adsabs.harvard.edu/abs/1997ApJ...486..928B}
}

@article{kocevski2003connection,
  title={The connection between spectral evolution and gamma-ray burst lag},
  author={Kocevski, Dan and Liang, Edison},
  journal={\apj},
  volume={594},
  number={1},
  pages={385},
  year={2003},
  publisher={IOP Publishing}
}

@article{ryde2005interpretations,
  title={Interpretations of gamma-ray burst spectroscopy-I. Analytical and numerical study of spectral lags},
  author={Ryde, Felix},
  journal={\aap},
  volume={429},
  number={3},
  pages={869--879},
  year={2005},
  publisher={EDP Sciences}
}

@article{shao2017new,
  title={A new measurement of the spectral lag of gamma-ray bursts and its implications for spectral evolution behaviors},
  author={Shao, Lang and Zhang, Bin-Bin and Wang, Fu-Ri and Wu, Xue-Feng and Cheng, Ye-Hao and Zhang, Xi and Yu, Bang-Yao and Xi, Bao-Jia and Wang, Xue and Feng, Huan-Xue and others},
  journal={\apj},
  volume={844},
  number={2},
  pages={126},
  year={2017},
  publisher={IOP Publishing}
}

@article{peng2011spectral,
  title={Spectral lag of gamma-ray bursts caused by the intrinsic spectral evolution and the curvature effect},
  author={Peng, ZY and Yin, Y and Bi, XW and Bao, YY and Ma, L},
  journal={Astron. Nachr.},
  volume={332},
  number={1},
  pages={92--101},
  year={2011},
  publisher={Wiley Online Library}
}

@article{uhm2016evidence,
  title={Evidence of bulk acceleration of the GRB X-ray flare emission region},
  author={Uhm, Z Lucas and Zhang, Bing},
  journal={\apjl},
  volume={824},
  number={1},
  pages={L16},
  year={2016},
  publisher={IOP Publishing}
}

@article{chakrabarti2018spectral,
  title={Spectral evolution of GRBs with negative spectral lag using Fermi GBM observations},
  author={Chakrabarti, Arundhati and Chaudhury, Kishor and Sarkar, Samir K and Bhadra, Arunava},
  journal={J. High Energy Astrophys.},
  volume={18},
  pages={15--20},
  year={2018},
  publisher={Elsevier}
}

@article{meegan2009fermi,
  title={The Fermi gamma-ray burst monitor},
  author={Meegan, Charles and Lichti, Giselher and Bhat, PN and Bissaldi, Elisabetta and Briggs, Michael S and Connaughton, Valerie and Diehl, Roland and Fishman, Gerald and Greiner, Jochen and Hoover, Andrew S and others},
  journal={\apj},
  volume={702},
  number={1},
  pages={791},
  year={2009},
  publisher={IOP Publishing}
}

@article{atwood2009large,
  title={The large area telescope on the Fermi gamma-ray space telescope mission},
  author={Atwood, William B and Abdo, Aous A and Ackermann, Markus and Althouse, W and Anderson, B and Axelsson, M and Baldini, Luca and Ballet, J and Band, DL and Barbiellini, Guido and others},
  journal={\apj},
  volume={697},
  number={2},
  pages={1071},
  year={2009},
  publisher={IOP Publishing}
}

@article{pelassa2010lat,
  title={The LAT Low-Energy technique for Fermi Gamma-Ray Bursts spectral analysis},
  author={Pelassa, V and Preece, R and Piron, F and Omodei, N and Guiriec, S},
  journal={arXiv e-prints},
  year={2010},
  eprint={1002.2617},
  archivePrefix={arXiv},
  primaryClass={astro-ph.HE}
}

@article{gupta2021grb,
  title={GRB 140102A: insight into prompt spectral evolution and early optical afterglow emission},
  author={Gupta, Rahul and Oates, SR and Pandey, SB and Castro-Tirado, AJ and Joshi, Jagdish C and Hu, YD and Valeev, AF and Zhang, BB and Zhang, Z and Kumar, Amit and others},
  journal={\mnras},
  volume={505},
  number={3},
  pages={4086--4105},
  year={2021},
  publisher={Oxford University Press}
}

@article{bovsnjak2014spectral,
  title={Spectral evolution in gamma-ray bursts: Predictions of the internal shock model and comparison to observations},
  author={Bo{\v{s}}njak, {\v{Z}}eljka and Daigne, Fr{\'e}d{\'e}ric},
  journal={\aap},
  volume={568},
  pages={A45},
  year={2014},
  publisher={EDP Sciences}
}

@article{granot2008opacity,
  title={Opacity buildup in impulsive relativistic sources},
  author={Granot, Jonathan and Cohen-Tanugi, Johann and do Couto e Silva, Eduardo},
  journal={\apj},
  volume={677},
  number={1},
  pages={92--126},
  year={2008}
}

@ARTICLE{hakkila2011unification,
       author = {{Hakkila}, Jon and {Preece}, Robert D.},
        title = "{Unification of Pulses in Long and Short Gamma-Ray Bursts:
                  Evidence from Pulse Properties and Their Correlations}",
      journal = {\apj},
         year = 2011,
        month = oct,
       volume = {740},
       number = {2},
          eid = {104},
        pages = {104},
          doi = {10.1088/0004-637X/740/2/104},
archivePrefix = {arXiv},
       eprint = {1103.5434},
 primaryClass = {astro-ph.HE},
       adsurl = {https://ui.adsabs.harvard.edu/abs/2011ApJ...740..104H}
}

@ARTICLE{lu2018comprehensive,
       author = {{Lu}, Rui-Jing and {Liang}, Yun-Feng and {Lin}, Da-Bin and
                 {L{\"u}}, Jing and {Wang}, Xiang-Gao and {L{\"u}}, Hou-Jun and
                 {Liu}, Hong-Bang and {Liang}, En-Wei and {Zhang}, Bing},
        title = "{A Comprehensive Analysis of Fermi Gamma-Ray Burst Data. IV.
                  Spectral Lag and its Relation to $E_{\rm p}$ Evolution}",
      journal = {\apj},
         year = 2018,
        month = oct,
       volume = {865},
       number = {2},
          eid = {153},
        pages = {153},
          doi = {10.3847/1538-4357/aada16},
archivePrefix = {arXiv},
       eprint = {1808.00636},
 primaryClass = {astro-ph.HE},
       adsurl = {https://ui.adsabs.harvard.edu/abs/2018ApJ...865..153L}
}

@article{maraventano2026time,
  title={Time lags as a proxy of the spectral evolution in gamma-ray bursts},
  author={Maraventano, C and Daigne, F and Mochkovitch, R and Nava, L and Ghirlanda, G and Di Salvo, T},
  journal={\aap},
  volume={711},
  pages={A234},
  year={2026},
  publisher={EDP Sciences}
}

@article{yonetoku2004gamma,
  title={Gamma-ray burst formation rate inferred from the spectral peak energy-peak luminosity relation},
  author={Yonetoku, Daisuke and Murakami, Toshio and Nakamura, T and Yamazaki, Ryo and Inoue, AK and Ioka, K},
  journal={\apj},
  volume={609},
  number={2},
  pages={935--951},
  year={2004}
}

@ARTICLE{golenetskii1983,
  author  = {{Golenetskii}, S.~V. and {Mazets}, E.~P. and {Aptekar}, R.~L. and
             {Ilyinskii}, V.~N.},
  title   = "{Correlation between luminosity and temperature in $\gamma$-ray
             burst sources}",
  journal = {Nature},
  year    = 1983,
  volume  = {306},
  number  = {5942},
  pages   = {451-453},
  doi     = {10.1038/306451a0}
}

@ARTICLE{borgonovo2001,
  author  = {{Borgonovo}, L. and {Ryde}, F.},
  title   = "{On the Hardness-Intensity Correlation in Gamma-Ray Burst Pulses}",
  journal = {\apj},
  year    = 2001,
  volume  = {548},
  number  = {2},
  pages   = {770-786},
  doi     = {10.1086/319008}
}

@ARTICLE{ghirlanda2010,
  author  = {{Ghirlanda}, G. and {Nava}, L. and {Ghisellini}, G.},
  title   = "{Spectral-luminosity relation within individual Fermi gamma rays
             bursts}",
  journal = {\aap},
  year    = 2010,
  volume  = {511},
  pages   = {A43},
  doi     = {10.1051/0004-6361/200913134}
}

@ARTICLE{lu2010,
  author  = {{Lu}, R.-J. and {Hou}, S.-J. and {Liang}, E.-W.},
  title   = "{The $E_{\rm p}$-Flux Correlation in the Rising and Decaying
             Phases of Gamma-Ray Burst Pulses: Evidence for Viewing Angle
             Effect?}",
  journal = {\apj},
  year    = 2010,
  volume  = {720},
  number  = {2},
  pages   = {1146-1154},
  doi     = {10.1088/0004-637X/720/2/1146}
}

@ARTICLE{burgess2019,
  author  = {{Burgess}, J.~M.},
  title   = "{The rest-frame Golenetskii correlation via a hierarchical
             Bayesian analysis}",
  journal = {\mnras},
  year    = 2019,
  volume  = {485},
  number  = {1},
  pages   = {1262-1277},
  doi     = {10.1093/mnras/stx1159}
}

@ARTICLE{yu2016,
  author  = {{Yu}, H.-F. and {Preece}, R.~D. and {Greiner}, J. and others},
  title   = "{The Fermi GBM gamma-ray burst time-resolved spectral catalog:
             brightest bursts in the first four years}",
  journal = {\aap},
  year    = 2016,
  volume  = {588},
  pages   = {A135},
  doi     = {10.1051/0004-6361/201527509}
}

@ARTICLE{wang2024,
  author  = {{Wang}, W.-K. and {Xie}, W. and {Gao}, Z.-F. and others},
  title   = "{Time-resolved Spectral Properties of Fermi-GBM Bright Long
             Gamma-Ray Bursts}",
  journal = {Res. Astron. Astrophys.},
  year    = 2024,
  volume  = {24},
  number  = {2},
  pages   = {025006}
}

@ARTICLE{poolakkil2021fermi,
  author  = {{Poolakkil}, S. and {Preece}, R. and {Fletcher}, C. and
             {Goldstein}, A. and {Bhat}, P.~N. and {Bissaldi}, E. and
             {Briggs}, M.~S. and {Burns}, E. and {Cleveland}, W.~H. and
             {Giles}, M.~M. and {Hui}, C.~M. and {Kocevski}, D. and
             {Lesage}, S. and {Mailyan}, B. and {Malacaria}, C. and
             {Paciesas}, W.~S. and {Roberts}, O.~J. and {Veres}, P. and
             {von Kienlin}, A. and {Wilson-Hodge}, C.~A.},
  title   = {{The Fermi-GBM Gamma-Ray Burst Spectral Catalog: 10 yr of Data}},
  journal = {ApJ},
  year    = 2021,
  volume  = {913},
  number  = {1},
  pages   = {60},
  doi     = {10.3847/1538-4357/abf24d}
}

@ARTICLE{svensson1987nonthermal,
  author  = {{Svensson}, R.},
  title   = {{Non-thermal pair production in compact X-ray sources:
             first-order Compton cascades in soft radiation fields}},
  journal = {MNRAS},
  year    = 1987,
  volume  = {227},
  pages   = {403}
}

\begin{appendix}

\section{The analytic lag formula} \label{sec:link}
\label{sec:analytic}

\begin{figure*}[!ht]
\centering
\includegraphics[width=\textwidth]{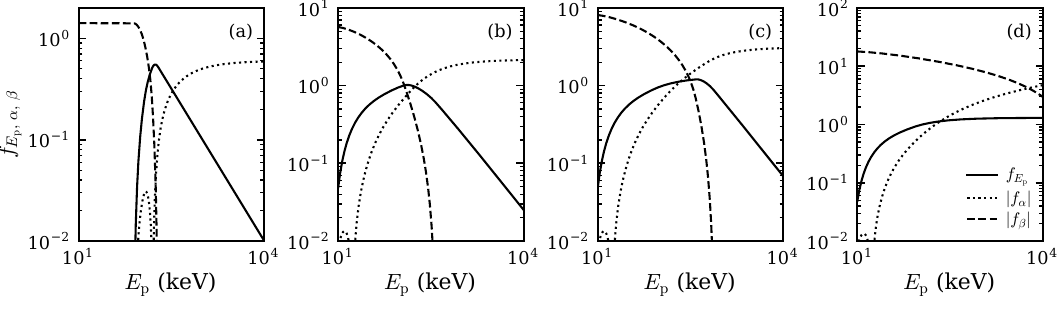}
\caption{Absolute values of the three functions $f_{E_{\rm p}}$ (solid line),
$|f_\alpha|$ (dotted line), and $|f_\beta|$ (dashed line) as a function of
$E_{\rm p}$, for the following energy bands: (a) [100--150]~keV and
[200--250]~keV; (b) [10--100]~keV and [150--500]~keV; (c) [10--100]~keV and
[500--1000]~keV; (d) [10--100]~keV and [30--100]~MeV. All panels share the
same abscissa and the same ordinate quantity, but the vertical range differs
from panel to panel. In all panels $\alpha=-1$ and $\beta=-2.3$. The bands are
defined in the source frame; those of panels (b)--(d) correspond to bands 1 to
4 of Sect.~\ref{sec:synthetic} for a source at $z=0$.}
\label{fig:f1}
\end{figure*}

When lags result from the hard-to-soft evolution of a single-component
spectrum, the analytic approximation derived by \citet{hafizi2007time} relates
the lag directly to the spectral evolution. The lag between two rest-frame
energy bands $[E_1,E_2]$ and $[E_3,E_4]$, with $[E_1,E_2]$ the softer of the
two, is obtained by writing the hard-band light curve as the soft-band one
multiplied by the hard-to-soft ratio ${\cal F}$ defined below, imposing that
this product is at its maximum, and expanding the pulse shape and the spectral
parameters around the pulse maximum at time $t_{12}$ in the low-energy band.
It reads
\begin{equation}
    \tau=\,\frac{f_{E_{\rm p}}\times {\dot e}_{\rm p}+f_{\alpha}\times {\dot a}
    +f_{\beta}\times {\dot b}}{\cal C}\times t_{\rm p},
    \label{eq:lag}
\end{equation}
where $\tau$ is the delay of the peak in the softer band with respect to the
peak in the harder band, so that $\tau>0$ when the harder band peaks first and
$\tau<0$ when it is delayed, $t_{\rm p}$ is the pulse duration, and
\begin{equation}
    f_X=\frac{\partial\,\log\,{\cal F}}{\partial\,\log\,X}\Big|_{t_{12}}
\ \ \ \ {\rm with}\ \ \ \
    {\cal F}(t)=\frac{\int_{E_3/E_{\rm p}(t)}^{E_4/E_{\rm p}(t)}\,
    {\cal B}(u,t)\,{\rm d}u}
    {\int_{E_1/E_{\rm p}(t)}^{E_2/E_{\rm p}(t)}\,{\cal B}(u,t)\,{\rm d}u}\,.
    \label{eq:fX}
\end{equation}
Here ${\cal B}(u,t)$, with $u=E/E_{\rm p}(t)$, is the spectral shape at time
$t$, assumed to be a Band function with peak energy $E_{\rm p}(t)$ and low- and
high-energy photon indices $\alpha(t)$ and $\beta(t)$. Since $\alpha$ and
$\beta$ are negative, $f_\alpha$ and $f_\beta$ are defined with $X=|\alpha|$
and $X=|\beta|$. The normalized time derivatives
${\dot e}_{\rm p}$, ${\dot a}$, and ${\dot b}$ are given by
\begin{equation}
    {\dot e}_{\rm p}=\frac{\dot E_{\rm p}(t_{12})}{E_{\rm p}(t_{12})}t_{\rm p}\ \ ,\ \
    {\dot a}=\frac{\dot \alpha(t_{12})}{\alpha(t_{12})}t_{\rm p}\ \ ,\ \
    {\dot b}=\frac{\dot \beta(t_{12})}{\beta(t_{12})}t_{\rm p}\,,
    \label{eq:derivs}
\end{equation}

$t_{\rm p}$ is a timescale of the order of the pulse duration, introduced only
to make the derivatives of Eq.~(\ref{eq:derivs}) and the curvature of
Eq.~(\ref{eq:curvature}) dimensionless. It cancels between them, so that $\tau$
does not depend on how it is defined: what sets the lag is the ratio between the
logarithmic rates of change of the spectral parameters and the curvature of the
light curve at its maximum, both measured on the same clock. 

Finally, the concavity parameter
${\cal C}$ is
\begin{equation}
    {\cal C}=\frac{\ddot N(t_{12})}{N(t_{12})}\,t_{\rm p}^2\,,
    \label{eq:curvature}
\end{equation}
where $N(t)$ is the count rate in band $[E_1,E_2]$. It is negative, the light
curve being concave at its maximum. 

Eq.~(\ref{eq:lag}) thus shows that the lag is the sum of three contributions,
one for each spectral parameter. Each is the product of a weight $f_X$, which
measures how sensitive the band ratio ${\cal F}$ is to that parameter and
depends only on the instantaneous spectral shape and on the chosen bands, and of
a term ${\dot e}_{\rm p}$, $\dot a$, or $\dot b$, which carries the time
evolution.

Fig.~\ref{fig:f1} shows $f_{E_{\rm p}}$, $f_\alpha$, and $f_\beta$ as functions
of $E_{\rm p}$, computed for $\alpha=-1$ and $\beta=-2.3$ and plotted as absolute
values. Panel (a) refers to the rest-frame bands 100--150~keV and 200--250~keV, and panels (b)--(d) to the
three pairs formed by band 1 and each of the other three bands, to which they
correspond for a source at $z=0$. In each panel the behavior of the three functions follows from the
position of the two bands relative to the break of the Band function, which lies
at $E_{\rm b}=(\alpha-\beta)E_{\rm p}/(2+\alpha)\simeq1.3\,E_{\rm p}$ for these
indices.

In panel (a) the two bands are close to each other and to the break. For
$E_{\rm p}\lesssim80$~keV both lie above the break, where the spectrum is a power
law of index $\beta$: the band ratio is then independent of $E_{\rm p}$ and
$\alpha$. For $E_{\rm p}\gtrsim190$~keV both lie below the break and the ratio no
longer depends on $\beta$. As the spectral indices do not evolve in this simple example
($\dot a=\dot b=0$ in Eq.~(\ref{eq:lag})), the lag is therefore expected to
vanish below about 100~keV, to be largest around 200~keV, and to decrease
steadily above. If instead $\alpha$ and $\beta$ were evolving, the lag would be controlled by
the change in $\beta$ for $E_{\rm p}\lesssim100$~keV and by the change in
$\alpha$ for $E_{\rm p}\gtrsim500$~keV. We compare the lags predicted for this
pair with the measurements of \citet{bernardini2015comparing} in
Appendix~\ref{sec:laglum}.

For the band pairs of panels (b)--(d), $f_{E_{\rm p}}>0$, because a higher peak
energy raises the hard-to-soft band ratio ${\cal F}$, whereas $f_\alpha<0$ and
$f_\beta<0$, because a steeper spectrum lowers it. Since $E_{\rm p}$ decreases
with time, ${\dot e}_{\rm p}<0$, and as ${\cal C}<0$ the $E_{\rm p}$ term alone
gives $\tau>0$, that is, the harder band peaking first, as expected for a
hard-to-soft evolution. An index becoming less negative has $\dot a<0$ or
$\dot b<0$ and, multiplied by a negative $f$, enters the numerator with the
opposite sign: it contributes to the lag with the opposite sign to the evolution
of $E_{\rm p}$, delaying the harder band.

Panel (d), which corresponds to the pair 10--100~keV and 30--100~MeV used to
compute the high-energy lag $\tau_{14}$, is of particular interest for what
follows. The two bands are separated by two and a half decades in energy, so that
for $E_{\rm p}$ up to a few MeV the hard band lies well above the break, on the
$\beta$ portion of the spectrum. For $E_{\rm p}$ between 0.1 and 3~MeV,
$|f_\beta|$ therefore exceeds $f_{E_{\rm p}}$ by a factor that decreases from 14
to 4.5, and $|f_\alpha|$ by a factor that decreases from 23 to 1.6. The lag
$\tau_{14}$ is thus expected to be dominated by the evolution of the high-energy
spectral index rather than by that of $E_{\rm p}$. Only above about 6~MeV, where
$|f_\alpha|$ becomes larger than $|f_\beta|$, does the low-energy index take over.

In this work, we estimate the lag as the difference between the peak times of a
given pulse in the two energy bands. It differs from the approach usually
adopted for real data, where lags are obtained from the cross-correlation of the
light curves in the two bands. In practice the two methods give similar results
when applied to a single pulse; for more complex light curves made of several
pulses of comparable intensity, however, the cross-correlation method
effectively returns an average lag over the individual pulses. Since we consider
single pulses throughout this work, we adopt the peak-time difference for
estimating the lag.

\section{The lag--luminosity relation} \label{sec:laglum}

A correlation between spectral lag and luminosity, in the sense that more
luminous bursts have shorter lags, has been reported in the literature
\citep{norris2000connection}. If lags arise from the spectral evolution of a
single component, as in Eq.~(\ref{eq:lag}), and the peak energy increases with
luminosity, such a correlation might follow naturally. We therefore ask whether
spectral evolution alone predicts a lag--luminosity relation, and whether the
prediction agrees with the data.

\begin{figure}
\centering
\includegraphics[width=\columnwidth]{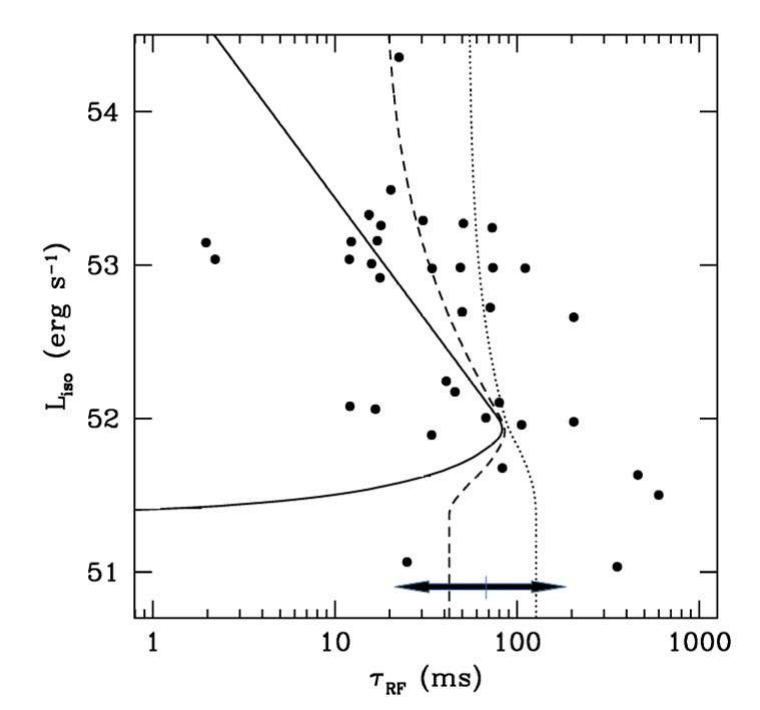}
\caption{Lag--luminosity relation predicted by spectral evolution, for the band
pair 100--150~keV and 200--250~keV. The abscissa $\tau_{\rm RF}$ is the rest-frame lag $\tau$ of Eq.~(\ref{eq:lag}), given here in milliseconds, and the ordinate is the isotropic-equivalent peak luminosity. The pulse has a duration of 3~s and a concavity parameter ${\cal C}=-5$, with $\alpha=-1$, $\beta=-2.3$, and ${\dot e}_{\rm p}=-0.3$. The solid, dashed, and dotted lines correspond, respectively, to $\dot a=\dot b=0$, $0.1$, and $0.2$. The arrow indicates the horizontal shift resulting from increasing or decreasing the ratio
$t_{\rm p}/|{\cal C}|$ by a factor of three. The dots are the data of
\citet{bernardini2015comparing}. Both the lags and the two energy intervals are
defined in the source frame.}
\label{fig:llr}
\end{figure}

The peak energy correlates with the luminosity through the Yonetoku
relation \citep{yonetoku2004gamma},
\begin{equation}
    E_{\rm p}\approx 200\,L_{\rm peak,52}^{0.5}\ \ {\rm keV}\,,
    \label{eq:yonetoku}
\end{equation}
where $L_{\rm peak}$ is the bolometric luminosity at the maximum of the pulse, $L_{\rm peak,52}$ the same quantity in units of $10^{52}$~erg~s$^{-1}$, and $E_{\rm p}$ is the source-frame peak energy. Elsewhere $L$ denotes the instantaneous bolometric luminosity. Thus, Eq.~(\ref{eq:lag}) can be
used to predict how the lag should depend on the luminosity. Because
Eq.~(\ref{eq:lag}) is evaluated at the pulse maximum, where the luminosity
equals the peak luminosity, and the weights $f_X$ depend on the luminosity only
through $E_{\rm p}$, the Yonetoku relation is all that is needed to turn the lag
into a function of $L$, once $t_{\rm p}$, ${\cal C}$, and the evolution terms
are fixed. We apply it to the pair of rest-frame bands of Fig.~\ref{fig:f1}a,
because \citet{bernardini2015comparing} measured the lags between these same
bands for a sample of GRBs of known redshift and luminosity, which allows a
direct comparison between prediction and data. These bands differ from the four
used in the rest of this work. The result is shown in Fig.~\ref{fig:llr}, where the data
of \citet{bernardini2015comparing} are shown for comparison.

The adopted spectral and temporal parameters are $\alpha=-1$, $\beta=-2.3$,
$t_{\rm p}=3$~s, ${\cal C}=-5$, and ${\dot e}_{\rm p}=-0.3$, with
$\dot a=\dot b=0$ (solid line), $0.1$ (dashed line), and $0.2$ (dotted line).
For a Gaussian pulse of standard deviation $\sigma$ one has
${\cal C}=-(t_{\rm p}/\sigma)^2$, so that ${\cal C}=-5$ corresponds to
$\sigma\simeq1.3$~s. Since $\dot a$ and $\dot b$ are normalized by $\alpha$ and
$\beta$ themselves, which are negative, the positive values adopted here
correspond to both indices becoming more negative with time, that is, to a
steepening of the spectrum. This is the case labeled $\alpha_d\,\beta_d$ in
Table~\ref{tab:values} of Sect.~\ref{sec:lagsevol}. Changing $t_{\rm p}$ or $|{\cal C}|$ shifts the
curves horizontally, as indicated by the arrow in Fig.~\ref{fig:llr}. 

Spectral evolution alone predicts only a weak lag--luminosity relation. In the
model the luminosity enters through $E_{\rm p}$ alone, and above
$10^{52}$~erg~s$^{-1}$ the predicted curves are nearly vertical: the lag changes
by about a factor of three while the luminosity changes by two decades. Below
that value the curves turn over sharply, because $E_{\rm p}$ then falls below
the band pair and the lag collapses, as expected from Fig.~\ref{fig:f1}a.
Moreover, since the lag scales as
$t_{\rm p}/|{\cal C}|$, bursts with different pulse shapes would scatter
horizontally around any given curve (arrow in Fig.~\ref{fig:llr}) rather than
follow a single relation. The data are consistent with this picture: the
observed points form a cloud with no clear trend, spanning more than a decade in
lag at any given luminosity, and the only feature that survives in both the data
and the curves is a weak tendency for the most luminous bursts to have somewhat
shorter lags. We find the same
weak trend in the numerical calculations of Sect.~\ref{sec:synthetic}, where the high-energy lag
$\tau_{14}$, although defined between different energy bands than those of \citet{bernardini2015comparing}, is similarly almost
independent of $L_{\rm peak}$ except in a restricted corner of the parameter
space.

\end{appendix}

\end{document}